\documentclass[
 reprint,
 amsmath,
 amssymb,
 aps,
 prd,
 nofootinbib,
 longbibliography
]{revtex4-2}

\usepackage{graphicx}
\usepackage{dcolumn}
\usepackage{color}
\usepackage{bm}
\usepackage{lipsum}
\usepackage{hyperref}
\hypersetup{colorlinks=true, linkcolor=blue}

\begin{document}

\preprint{APS/123-QED}

\title{Where are the caustics? Suppression of radio caustics in refractive scintillation}

\author{Najem Abaakil}
\email{najem@alumni.stanford.edu}
\affiliation{
 Department of Physics, Stanford University, Stanford, California 94305, USA
}
\affiliation{
 Kavli Institute for Particle Astrophysics and Cosmology, P.O. Box 2450, Stanford University, Stanford, California 94305, USA
}

\author{Dylan L. Jow}
\email{dylanjow@stanford.edu}
\affiliation{
 Kavli Institute for Particle Astrophysics and Cosmology, P.O. Box 2450, Stanford University, Stanford, California 94305, USA
}

\date{\today}

\begin{abstract}

Observations reveal that, for several sight-lines, pulsar scintillation is dominated by refractive scattering through intermittent, discrete structures in the interstellar medium (ISM). One challenge to accounting for all scintillation using this intermittent picture relates to the formation of radio caustics. Caustics are a generic prediction of refractive scattering, and they appear in related plasma lensing phenomena such as the ``extreme scattering events’’ (ESEs) of pulsars and quasars. However, caustics have not been observed in ordinary scintillation, a fact which is difficult to account for using purely intermittent scattering. Here, we propose that caustics may be suppressed in the intensity profile of pulsars by introducing small-scale substructure within discrete, thin lenses along the line of sight. We demonstrate this possibility through a theoretical investigation of radio scattering by either one or two one-dimensional thin screens in the limit of geometric optics. Furthermore, by treating caustic profiles in the stationary phase approximation, we explicitly identify the substructure conditions under which this caustic suppression effect obtains. In particular, for an au-scale lens, we find that caustics may be destroyed for an excess electron column density lying between $\sim 10^{10}$ and $10^{14}\,{\rm cm}^{-2}$ and a substructure scale no greater than $\sim 10^{-2}\,{\rm au}$. We offer a possible avenue towards testing this picture of scattering using existing observations, by identifying characteristic caustic signatures in single-pulse statistics. Ultimately, this work provides a simple framework through which the absence of caustics can be used to make meaningful inferences about structure in the ISM. 
\end{abstract}

\maketitle

\section{\label{sec:intro} Introduction}

Radio emission from pulsars is scattered by plasma in the interstellar medium (ISM). Due to the coherence of the emission and the compactness of the source, this multi-path propagation results in an interference phenomenon known as interstellar scintillation. Scintillation manifests in the dynamic spectra of these sources---the intensity of the signal as a function of the time and frequency of the observation---as fluctuations on scales ranging from minutes and hours to weeks and months \cite{scheuer_amplitude_1968, rickett_frequency_1969, lang_interstellar_1969, cole_long_1970, narayan_physics_1992}. Pulsar scintillation is a powerful probe of density fluctuations in the ISM on tiny scales, at least as small as $\sim 1\,{\rm au}$, and potentially down to even $\sim 1000\,{\rm km}$ \cite{rickett_radio_1990}.

Early efforts to understand pulsar scintillation modeled the phenomenon as diffractive scattering by turbulent eddies in the intervening plasma. Under this view, scintillation is dominated by scattering by small-scale structures distributed volumetrically along the entire line of sight. Additionally, the plasma itself is taken to be statistically isotropic, exhibiting a power spectrum of density fluctuations that follows a Kolmogorov power law \citep{narayan_physics_1992, lovelace_theory_1970, lee_strong_1975, armstrong_density_1981, sieber_causal_1982, rickett_slow_1984, blandford_low-frequency_1985, spangler_observations_1988}. Observations of pulsar scintillation have long been found to be consistent with this viewpoint, including in more recent studies (e.g., Ref. \citep{ocker_pulsar_2024}). However, over the last several decades, this volumetric picture has gradually been challenged on both observational and theoretical grounds. Theoretical studies of turbulence have begun to emphasize the importance of spontaneous intermittent structures in turbulent media which a simple isotropic power spectrum treatment does not include \citep{Hopkins2013, Squire2017MNRASintermittency, Beattie2022}. Observationally, the detailed study of a few nearby pulsars has shown that, in these cases, scintillation is dominated by refractive scattering from a few intermittent structures or ``screens" \citep{brisken_100_2010, sprenger_double-lens_2022, zhu_pulsar_2023, chen_transient_2025}.

The intermittent refractive scattering picture of interstellar scintillation is motivated by the discovery of sharp parabolic features called scintillation arcs in the secondary spectra of pulsars---obtained by taking the two-dimensional Fourier transform of the dynamic spectra \cite{stinebring_faint_2001}. These scintillation arcs are pervasive in the secondary spectra of many pulsars \cite{stinebring_observational_2003, hill_deflection_2005, brisken_100_2010, stinebring_scintillation_2022, main_thousand_2023}. In a number of cases, they are accompanied by a collection of smaller, inverted parabolic ``arclets’’ with apices lying along the primary arc (e.g., Refs. \cite{brisken_100_2010} and \cite{ocker_pulsar_2024}). The presence of inverted arclets along a thin parabola indicates that the scintillation arises from isolated images separated by au-scales lying along a one-dimensional (highly anisotropic) scattering ``disk". Isolated images formed by an anisotropic scattering screen are easily accommodated by an intermittent refractive picture \citep{pen_pulsar_2014, liu_pulsar_2016}.  In contrast, volumetric diffractive scattering would require the highly improbable alignment of all the structures along the line of sight to reproduce the observed anisotropy. Moreover, diffractive scattering through a power-law of density fluctuations does not produce the isolated images that result in resolved inverted arclets. Thus, the viewpoint in which scattering is dominated by discrete, intermittent, and anisotropic structures is supported, at least for these particular sightlines. Notably, identifying the appropriate scattering regime is of critical importance when making physical inferences, as the scales inferred by the intermittent and volumetric pictures differ by several orders of magnitude (1 au vs. 1000 km, respectively) \citep{Jowregime2023}. While observations suggest that scintillation may arise from intermittent refractive screens, the physical origin of these structures remains unknown; although a number of possibilities have been suggested, including ultracompact ionized objects \cite{hill_deflection_2005} and corrugated magnetic reconnection sheets \cite{pen_pulsar_2014, simard_predicting_2018}. 

A natural question to ask, then, is whether \textit{all} pulsar scintillation can be accounted for by intermittent refractive structures. The absence of inverted arclets along certain sight-lines does not, in itself, rule out this picture---the addition of only one or two extra screens along the line of sight can effectively smear inverted arclets out without appealing to volumetric diffractive scattering. However, a more pressing challenge to this picture is the lack of caustics. Formally, caustics are defined in the geometric optics regime as the envelope formed by a family of light rays and are associated with locations in the source plane that produce infinite magnification. Importantly, caustics are a generic prediction of refractive scattering: when isolated images merge and disappear they become highly magnified. Correspondingly, if caustics were abundant in scintillation, the pulsar secondary spectra would exhibit incredibly bright mergers and disappearances of pairs of inverted arclets during the relative motion of the pulsar. However, while caustics are occasionally observed in the plasma lensing of compact radio sources (such as in the extreme scattering events (ESEs) of pulsars and quasars \cite{fiedler_extreme_1987, fiedler_summary_1994, jow_cusp_2024}) they have yet to be observed in ordinary pulsar scintillation. Here, we are motivated to investigate whether this absence can be accommodated without invoking any volumetric scattering effects, and, if so, to determine minimal conditions on the relevant plasma structures that allow for such a deficit in observed caustics.

In this paper, we present a theoretical study of compact radio emission scattered by thin-screen lenses located along the line of sight. We determine whether the addition of small-scale substructure onto an otherwise smooth lens is capable of eliminating caustics that we would otherwise expect to appear in the intensity profile of the source. We primarily treat this problem in the geometric optics regime. We find that the addition of small-scale substructure replaces any caustics that would have been produced by the unperturbed lens with a larger number of much narrower caustics. If these ``microcaustics'' are sufficiently narrow, they may become ``washed out’’ during the standard time-averaging employed to eliminate pulse-to-pulse variability in the production of raw dynamic spectra. After verifying that this effect can be realized at all, our objective is to determine the extent to which it depends on the physical scale and convergence of the substructure in question. Thus, if we assume that there is indeed no volumetric component to scattering, such that the lack of caustics is necessarily explained by a purely intermittent picture, we may use this absence to constrain the underlying structure of the ISM. Ultimately, for an au-scale lens, our analysis indicates that caustics may be suppressed for excess electron column densities between approximately $10^{10}$ and $10^{14}\,{\rm cm}^{-2}$, with a substructure scale no greater than $\sim 10^{-2}\,{\rm au}$.  Thus, we argue that the absence of caustics itself carries meaningful information about structure in the ISM.

This paper is organized as follows. In Section \ref{sec:theory}, we introduce the formalism for scattering by one-dimensional discrete lenses, including a discussion of the Kirchoff-Fresnel integral for a monochromatic point source and our procedure for encoding the presence and scale of substructure within a given lens. In Section \ref{sec:geometric-optics}, we discuss how this addition of substructure produces the aforementioned ``microcaustics'' in the regime of geometric optics. We also derive an explicit analytical relationship between the width of these ``microcaustics'' and the physical scale and convergence of the substructure, the implications of which are then explicitly discussed in Section \ref{sec:scintillation}, in the context of pulsar scintillation. From here, we consider a possible path towards evaluating this model using existing observations, by identifying characteristic signatures of caustics in single-pulse statistics. Finally, in Section \ref{sec:wave-optics}, we also consider scattering in the full wave optics regime for the sake of completeness. Here, we employ Picard-Lefschetz theory to assess the effects of diffractive substructure on the intensity profile of the source.

\section{Theoretical Preliminaries}\label{sec:theory}

\begin{figure*}[t]
    \includegraphics[width=\linewidth]{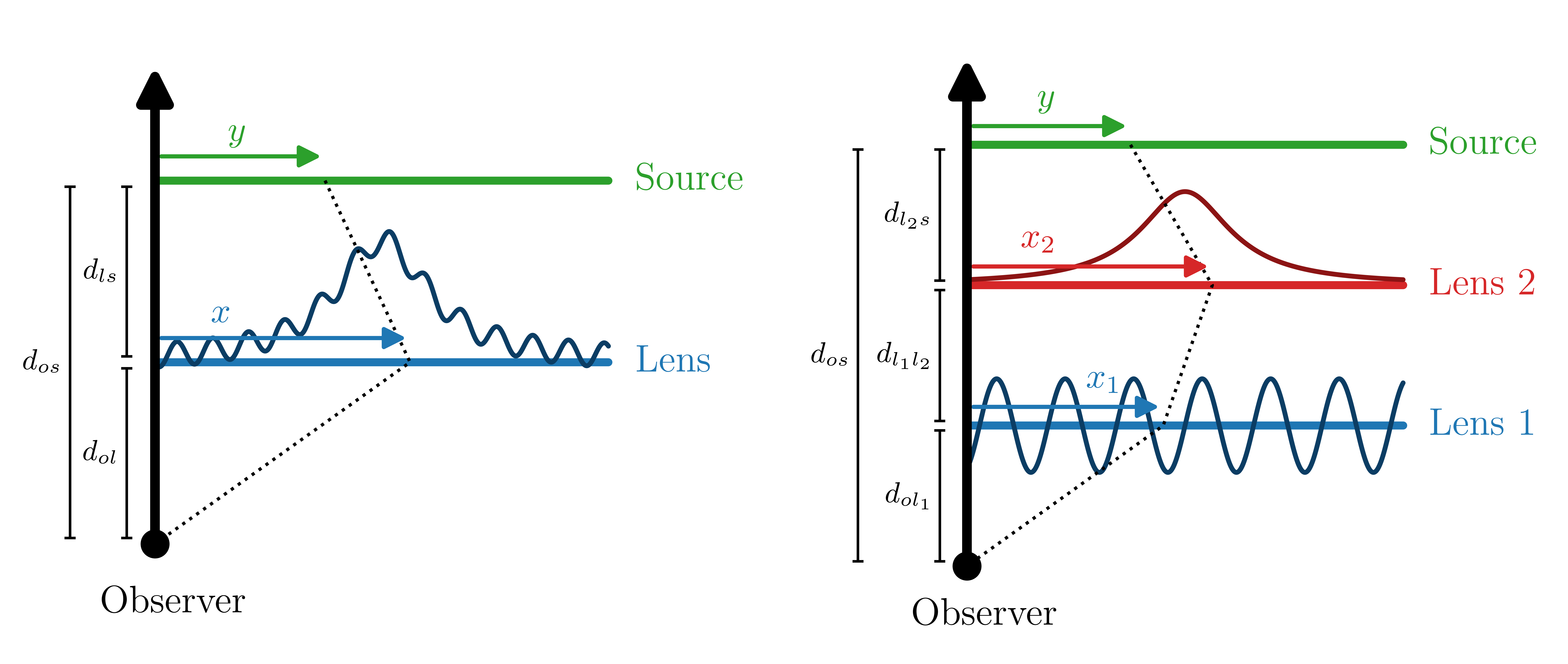}
    \caption{\label{fig:lens_schematic} Schematic representation of scattering by one-dimensional thin screens in the single-lens (left) and double-lens (right) cases. Dimensionless coordinate parameters are shown along each lens and source plane, and relevant distances are indicated along the line of sight. We also plot the lens potential $\psi$ corresponding to each lens, as well as a possible light trajectory from the source to the observer (dotted black).}
\end{figure*}

Here we consider the optics of a simple monochromatic point source. Adopting the refractive picture, we assume scattering in the ISM is dominated by discrete plasma structures situated intermittently along the line of sight which we model as one-dimensional, thin-screen lenses. We consider scattering by either one or two screens, though our approach is in principle generalizable to any number of thin screens. In both cases, we first consider a smooth lens that produces caustics in the intensity profile of the source. Subsequently, substructure is introduced either in the form of perturbation within the same lens (the single-lens case) or by the introduction of a second lens exhibiting small-scale structural variations (the double-lens case). In what follows, we provide a detailed description of our formalism in the context of scattering by a single lens, before briefly summarizing how these methods differ when we shift to the double-lens case.

\subsection{The Kirchhoff-Fresnel Integral} \label{subsec:kirchoff_fresnel_integral}

The wave field at the observer is represented by the Kirchhoff-Fresnel integral, which for a single lens takes the form\footnote{Throughout this paper, the subscripts $1$ and $2$ on the wave field $F$, intensity $I$, time delay $T$, lens potential $\psi$, lens map $\xi$, and electron column density $N_e$ are used to distinguish between the single- and double-lens cases, respectively. Whenever these subscripts are omitted, the expression may be applied in either case.}
\begin{equation} \label{eqn:kirchhoff_fresnel_single_dim}
    F_1(\hat{y}) = \sqrt{\frac{\omega}{2 \pi i \overline{d} c}} \int_{- \infty}^\infty \exp \left\{ i \omega \left[ \frac{(\hat{x} - \hat{y})^2}{2 \overline{d} c} + \hat{\psi}_1 (\hat{x})\right] \right\} d \hat{x} \, ,
\end{equation}
where the coordinates $\hat{x}$ and $\hat{y}$ parametrize the one-dimensional planes of the lens and of the source relative to the lens, respectively; $\omega$ is the frequency of radiation; $c$ is the speed of light; and
\begin{equation} \label{eqn:d_bar}
    \overline{d} \equiv \frac{d_{ol} d_{ls}}{d_{os}} \, ,
\end{equation}
where $d_{ol}$, $d_{ls}$, and $d_{os}$ are the observer-to-lens, lens-to-source, and observer-to-source distances, respectively (see the left panel of Fig. \ref{fig:lens_schematic}). The lens potential, $\hat{\psi}_1(\hat{x})$, encodes the phase delay induced by the scattering screen. It is related to the electron column density of the screen by \cite{feldbrugge_multiplane_2023, jow_theory_2024}
\begin{equation} \label{eqn:lens_potential_electron_density}
    \hat{\psi}_1(\hat{x}) = \frac{2 \pi r_e c}{\omega^2} N_{e,1} (\hat{x}) \, ,
\end{equation}
where $r_e$ is the classical electron radius and $N_{e,1}$ denotes the electron column density of the plasma in the lens plane. Note that $N_{e,1}$ may be positive or negative, depending on whether the lens exhibits electron over- or under-density, respectively.

For simplicity, we introduce dimensionless parameters. We introduce a fixed length scale $\ell$, chosen to correspond to the spatial extent of the lens, and subsequently define dimensionless parameters $x \equiv \hat{x} / \ell$ and $y \equiv \hat{y} / \ell$, as well as a dimensionless frequency $\nu$ and lens potential $\psi$:
\begin{equation} \label{eqn:dimless_frequency_lens_potential}
    \nu = \frac{\ell^2}{\overline{d} c} \omega \, ,\hspace{30pt} \psi(x) = \frac{\overline{d} c}{ \ell^2} \hat{\psi}(\ell x) \, .
\end{equation}
This yields a simplified form of the Kirchhoff-Fresnel integral, which in the single-lens case is
\begin{equation} \label{eqn:kirchhoff_fresnel_single}
    F_1(y) = \sqrt{\frac{\nu}{2 \pi i}} \int_{-\infty}^\infty e^{ i \nu T_1(x, y)} \, dx \, ,
\end{equation}
where the constant coefficient $\sqrt{\nu / 2 \pi i}$ is defined such that the wave field at the observer is unity in the absence of a lens. Additionally, $T_1$ denotes the time delay associated with the lens, which drives the dynamics of propagation between the source and the observer. For scattering by a single lens, the time delay is
\begin{equation} \label{eqn:time_delay_single}
    T_1(x, y) = \frac{1}{2} (x - y)^2 + \psi_1(x) \, .
\end{equation}
Here, the first term encodes a geometric contribution to the time delay, incurred by the shape of the path taken between the source and the observer. The second term corresponds to the contribution induced by the lens potential $\psi_1$.  From here, the intensity profile of the source is obtained immediately by simply taking the magnitude squared: $I_1(y) = |F_1(y)|^2 $.

In the single-lens case, we take the potential to be the sum of two components,
\begin{equation} \label{eqn:single_lens_potential}
    \psi_1(x) = \psi_{1,0}(x) + \delta \psi_1 (x) \, ,
\end{equation}
where the first term $\psi_{1,0}$ is a ``background'' contribution, exhibiting caustics. The second term, $\delta \psi_1$ corresponds to a small perturbation encoding the presence of substructure. For simplicity, we choose a rational (Lorentzian) background potential
\begin{equation} \label{eqn:single_background_lens_potential}
    \psi_{1,0}(x) = \frac{\kappa_0}{1 + x^2} \, ,
\end{equation}
where $\kappa_0$ denotes the convergence of the lens, together with a periodic perturbation
\begin{equation} \label{eqn:single_perturbation_lens_potential}
    \delta \psi_1(x) = 2 \kappa_1 \lambda^2 \sin(x / \lambda) \, ,
\end{equation}
where $\kappa_1$ and $\lambda$ denote the convergence of the perturbation and the scale of the substructure, respectively. The sinusoidal form of $\delta \psi_1$ is selected due to its analyticity, making the later wave optics evaluation straightforward. Note that since $\delta \psi_1$ corresponds to a perturbation of the lens potential, we assume the condition $2 \kappa_1 \lambda^2 \lesssim \kappa_0$.

Comparing this lens potential with Eqs. \eqref{eqn:lens_potential_electron_density}--\eqref{eqn:dimless_frequency_lens_potential}, we can relate $\kappa_0$, $\kappa_1$, and $\lambda$ to the amplitude of the electron column density $N_{e,1}^*$ by
\begin{equation} \label{eqn:params_electron_density}
    \kappa_0 + 2 \kappa_1 \lambda^2 \simeq \frac{2 \pi r_e c^2 \overline{d}}{\omega^2 \ell^2} N_{e,1}^* \, .
\end{equation}
For our purposes, we consider the addition of substructure on top of a fixed, background lens potential. Thus, we are primarily concerned with the \textit{excess} electron column density induced by the substructure, the amplitude of which we denote $\delta N_{e,1}^*$ in the single-lens case. Naturally, it may be related to the substructure parameters $\kappa_1$ and $\lambda$ by
\begin{equation} \label{eqn:substructure_params_electron_density}
    \kappa_1 \lambda^2 \simeq \frac{\pi r_e c^2 \overline{d}}{\omega^2 \ell^2} \delta N_{e,1}^* \, .
\end{equation}
Although we choose to work with dimensionless parameters throughout most of our analysis, this expression lets us directly relate them to the physical characteristics of the plasma.

\subsection{Optical Regimes} \label{subsec:optical_regimes}

We want to determine whether substructure can suppress caustics, which requires calculating the Kirchhoff-Fresnel integral. The methods we employ depend on the optical regime in which we wish to compute this integral. In the limit where $\nu$ is large, the Kirchhoff-Fresnel integral is dominated by real stationary points of the time delay, defined in the single-lens case by the condition $\partial_x T_1(x, y) = 0$. This condition defines the lens map $y = \xi_1(x)$, which gives the position of the source as a function of the position of its image(s) on the lens. For the time delay defined in Eq. \eqref{eqn:time_delay_single}, the corresponding lens map is
\begin{equation} \label{eqn:lens_map_single}
    y = \xi_1(x) \equiv x + \partial_x \psi_1(x) \, .
\end{equation}
For a given source position $y$, the locations of the corresponding images on the lens plane (i.e., the stationary points)  are given by the fiber $\xi_1^{-1}(y) = \{x_1, \ldots, x_n\}$. The Kirchhoff-Fresnel integral may be approximated by a coherent sum over the images:
\begin{equation} \label{eqn:stationary_phase_coherent_sum}
    F_1(y) \approx \sum_{x_j \in \xi_1^{-1}(y)} \frac{e^{i \nu T_1(x_j, y) - i \frac{\pi}{2} n_j}}{\sqrt{|\xi_1'(x_j)|}} \, .
\end{equation}
where $n_j$ is the Morse index, which takes on the value $0$ or $1$ depending on whether $x_j$ corresponds to a minimum or maximum of the time delay $T_1$, respectively. For our purposes, we consider the regime of geometric optics, which obtains as $\nu \rightarrow \infty$. In this limit, the intensity becomes an incoherent sum of the contributions of individual real images:
\begin{equation} \label{eqn:geometric_optics_incoherent_sum}
    I_1(y) \approx \sum_{x_j \in \xi_1^{-1}(y)} \frac{1}{|\xi_1'(x_j)|} \, ,
\end{equation}
where the final form has the benefit of being expressed entirely in terms of the lens map $\xi_1$. 

\begin{figure}[t]
\includegraphics[width=\linewidth]{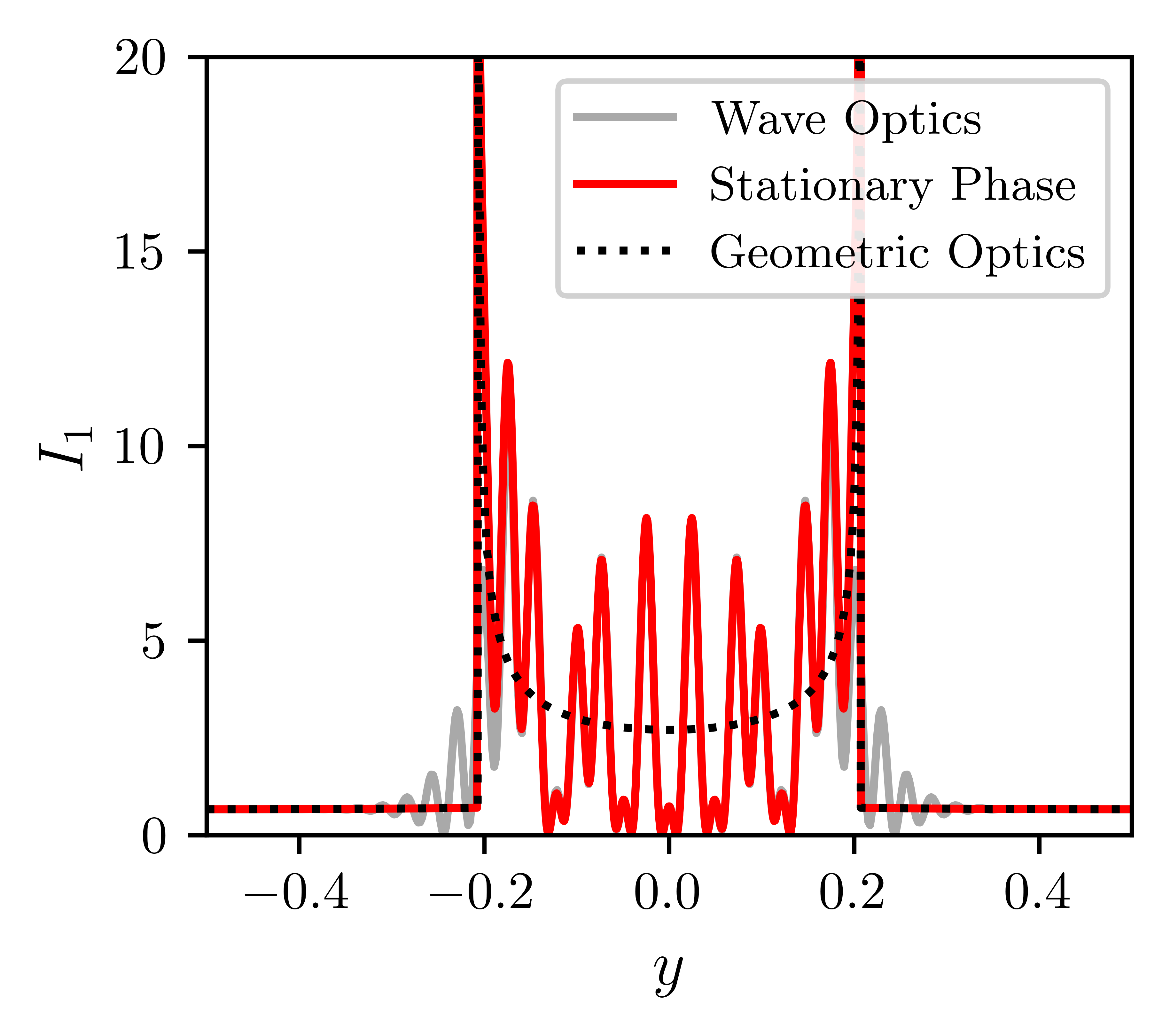}
\caption{\label{fig:intensity_regimes} Intensity profile for scattering by a single, unperturbed Lorentzian lens in different optical regimes. Computed for lens convergence $\kappa_0 = 1$ and dimensionless frequency $\nu = 200$ in the wave optics (solid gray), stationary phase (solid red), and geometric optics (dotted black) regimes.}
\end{figure}

Strictly speaking, making this additional assumption is not necessary, and we could choose to perform our calculations using only the stationary phase approximation in Eq. \eqref{eqn:stationary_phase_coherent_sum} instead. However, Eqs. \eqref{eqn:stationary_phase_coherent_sum} and \eqref{eqn:geometric_optics_incoherent_sum} exhibit the same behavior in the vicinity of caustics, as illustrated in Fig. \ref{fig:intensity_regimes} for an unperturbed Lorentzian lens. Given that this is the region of the intensity profile which interests us, we are justified in working exclusively within the realm of geometric optics, which has the added benefit of simplifying our calculations. In this regime, caustics are identified as points of infinite magnification: we say that the source exhibits a caustic at position $y$ if one (or more) of its images $x_j \in \xi_1^{-1}(y)$ has an intensity contribution $\mu_j = \infty$, where
\begin{equation} \label{eqn:geometric_optics_image_magnification}
    \mu_j \equiv |\xi_1'(x_j)|^{-1} \, .
\end{equation}
Caustics, then, may be located by identifying the roots of the derivative of the lens map. In the case of an unperturbed Lorentzian lens, these may be clearly identified by the sharp intensity peaks in Fig. \ref{fig:intensity_regimes}.

In contrast, in the regime where $\nu$ is small, neither of the approximations in Eqs. \eqref{eqn:stationary_phase_coherent_sum} and \eqref{eqn:geometric_optics_incoherent_sum} hold, and so obtaining the intensity profile of the source requires the exact computation of the Kirchhoff-Fresnel integral. Given the oscillatory nature of this integral, it is generally not amenable to the straightforward application of standard numerical integration techniques. Recently, Picard-Lefschetz theory has been applied to compute such integrals in the study of diffractive radio scattering phenomena \cite{feldbrugge_oscillatory_2023, feldbrugge_multiplane_2023, Jow2021, Jowregime2023}. We also follow this approach, which primarily involves carefully deforming the integration domain in the complex plane so as to obtain a non-oscillatory integral in our expression for the wave field and, consequently, the intensity. However, the details of this technique are rather involved, and so we relegate them to Section \ref{sec:wave-optics}.

Following \citet{Jowregime2023}, we introduce the parameter
\begin{equation} \label{eqn:epsilon_single}
    \epsilon_1 \equiv 2 \nu \kappa_1 \lambda^2 \, ,
\end{equation}
which separates the geometric/stationary phase regime from the wave optics/diffractive regime. In the single-lens case, the power series expansion of the Kirchhoff-Fresnel integral is then
\begin{eqnarray} \label{eqn:perturbative_expansion_single}
    F_1(y) &= &\sqrt{\frac{\nu}{2 \pi i}} \int \left[ 1 + i \epsilon_1 \sin(x / \lambda) \right] \exp \left\{i \nu \left[ \frac{1}{2} (x - y)^2 \right. \right. \nonumber \\
    & & \left. \left. + \, \psi_{1,0}(x) \bigg. \right] \right\} \, dx + \mathcal{O}(\epsilon_1^2) \, .
\end{eqnarray}
Thus, the wave field may be approximated by dropping higher-order terms if and only if the condition $\epsilon_1 \ll 1$ is satisfied, which implies that $\delta \psi_1$ is accurately treated as a very small perturbation on top of the background Lorentzian lens potential $\psi_{1,0}$. Thus, Eq. \eqref{eqn:perturbative_expansion_single} indicates that the difference in the intensity profile prior to and after the addition of substructure is small. It is therefore appropriate to associate this regime with diffractive wave optics \cite{Jowregime2023}. 

Crucially, this stands in contrast to the realm of geometric optics, which explicitly involves the interference of multiple images at the observer. Consequently, we associate this regime with the opposite condition $\epsilon_1 \gg 1$. Importantly, recall that since we consider $\delta \psi_1$ to encode \textit{sub}structure on top of the background lens potential $\psi_{1, 0}$, we are assuming $2 \kappa_1 \lambda^2 \lesssim \kappa_0$. As such, imposing the condition $\epsilon_1 \gg 1$ ensures that both summands in the lens potential $\psi_1$ may be treated geometrically, as needed. Apart from serving as a useful quantitative distinction between geometric and wave optics, the utility of the parameter $\epsilon_1$ (and its cognate in the double-lens case) will become particularly clear in Sections \ref{sec:scintillation} and \ref{sec:wave-optics}.

\subsection{The Double-Lens Case} \label{subsec:double_lens_case}

Much of the preceding discussion can be repeated verbatim for the double-lens case. Thus, it is sufficient to provide only a summary of the key quantities and formulas. To begin, as with the single-lens case, dimensionless quantities are derived using the same length scale $\ell$ and distance parameter $\overline{d}$---although the latter is now computed with respect to the lens closest to the source. As such, the Kirchhoff-Fresnel integral takes on the form of a double-integral:
\begin{equation} \label{eqn:kirchhoff_fresnel_double}
    F_2(y) = \frac{\nu \sqrt{D}}{2 \pi i} \int_{-\infty}^\infty \int_{-\infty}^\infty e^{ i \nu T_2(x_1, x_2, y)} \, dx_1 \, dx_2 \, ,
\end{equation}
where the two dimensionless coordinates $x_1$ and $x_2$ parametrize the lens screen closest to the observer and closest to the source, respectively. We introduce the constant
\begin{equation} \label{eqn:parameter_D}
    D \equiv \frac{d_{o l_1} d_{l_2 s}}{ d_{os} d_{l_1 l_2}} \, ,
\end{equation}
with distances $d_{o l_1}$, $d_{l_1 l_2}$, $d_{l_2 s}$, and $d_{os}$ between the source, lens, and observer planes defined according to the schematic in the right panel of Fig. \ref{fig:lens_schematic}. Additionally, the time delay for the double-lens case is\footnote{Throughout this paper, in the double-lens case, the subscripts $1$ and $2$ on the lens parameter $x$ and the additional subscripts $1$ and $2$ on the double-lens potential $\psi_2$ are used to distinguish between the lens closest to the observer and closest to the source, respectively.}
\begin{eqnarray} \label{eqn:time_delay_double}
    T_2(x_1, x_2, y) &= &\left[ \frac{1}{2} (x_2 - y)^2 + \psi_{2,2}(x_2) \right] \nonumber \\
    & &+ D \left[ \frac{1}{2} (x_1 - x_2)^2 + \psi_{2,1}(x_1) \right] \, , \;
\end{eqnarray}
which is simply a sum of time delays corresponding to the scattering by each of the two lenses, weighted by the dimensionless parameter $D$. In this case, the lens closest to the source is taken to be a smooth lens with a Lorentzian potential, while the lens closest to the observer introduces substructure in the form of a sinusoidal phase screen. That is,
\begin{eqnarray}\label{eqn:lens_potential_double_1}
    \psi_{2,1}(x_1) &= &2 \kappa_1 \lambda^2 \sin(x_1 / \lambda) \\
    \label{eqn:lens_potential_double_2} \psi_{2,2}(x_2) &= &\frac{\kappa_0}{1 + x_2^2}\, ,
\end{eqnarray} 
where $\kappa_0$, $\kappa_1$, and $\lambda$ are the familiar dimensionless parameters corresponding to the convergence of the Lorentzian lens, the convergence of the sinusoidal phase screen, and the scale of the substructure, respectively. These parameters may be related to the amplitude of the excess electron column density on the sinusoidal phase screen:
\begin{equation} \label{eqn:substructure_params_electron_density_double}
    \kappa_1 \lambda^2 \simeq \frac{1}{D (D + 1)} \frac{\pi r_e c^2 \overline{d}}{\omega^2 \ell^2} \delta N_{e,2}^* \, .
\end{equation}
As in the single-lens case, for the regime of geometric optics, the Kirchhoff-Fresnel integral is dominated by real stationary points in the time delay. In this case, however, these are obtained by simultaneously applying the conditions $\partial_{x_1} T_2(x_1, x_2, y) = 0$ and $\partial_{x_2} T_2(x_1, x_2, y) = 0$. This yields two partial lens maps $x_2 = \xi_{2, 1}(x_1)$ and $y = \xi_{2, 2}(x_1, x_2)$, respectively. These may in turn be combined to produce an expression for the overall lens map $y = \xi_2(x_1)$, in which case the intensity $I_2(y) = |F_2(y)|^2$ may once again be expressed as an incoherent sum of the contributions of individual real images:
\begin{equation} \label{eqn:geometric_optics_incoherent_sum_double}
    I_2(y) \approx \sum_{x_{1,j} \in \xi_2^{-1}(y)} \frac{1}{|\xi_2'(x_{1, j})|} \, ,
\end{equation}
where the positions of the images on the lens plane closest to the observer are given by the fiber $\xi_2^{-1}(y) = \{x_{1,1}, \ldots, x_{1,n}\}$.

Finally, the distinction between the regimes of geometric and wave optics continues to be relevant, though in this case the distinguishing parameter is
\begin{equation} \label{eqn:epsilon_double}
    \epsilon_2 \equiv 2 \nu D \kappa_1 \lambda^2 \, ,
\end{equation}
where we remark that a dependence on the separation between lenses has been introduced, encoded in the parameter $D$. 

\section{Geometric Optics} \label{sec:geometric-optics}

Our objective in this section is to demonstrate how the addition of substructure can eliminate caustics in the intensity profile of the source, in the geometric optics limit. The addition of substructure replaces the original caustics of the background lens with a much greater number of much narrower caustics. These ``microcaustics'' are more sensitive to finite source effects. As a result, time-averaging the intensity profile over a finite resolution (which is effectively a finite source effect), results in the microcaustics being ``washed out'', so long as they are sufficiently narrow. 

Our analysis consists of two parts. First, we verify that this effect is borne out for some choice of the substructure parameters $\kappa_1$, $\lambda$, and $D$. Then, we leverage the stationary phase approximation to obtain an explicit relation between these parameters and the width of the microcaustics formed. 

\subsection{Refractive Microcaustics} \label{subsec:refractive-microcaustics}

\begin{figure*}[t]
    \includegraphics[width=\linewidth]{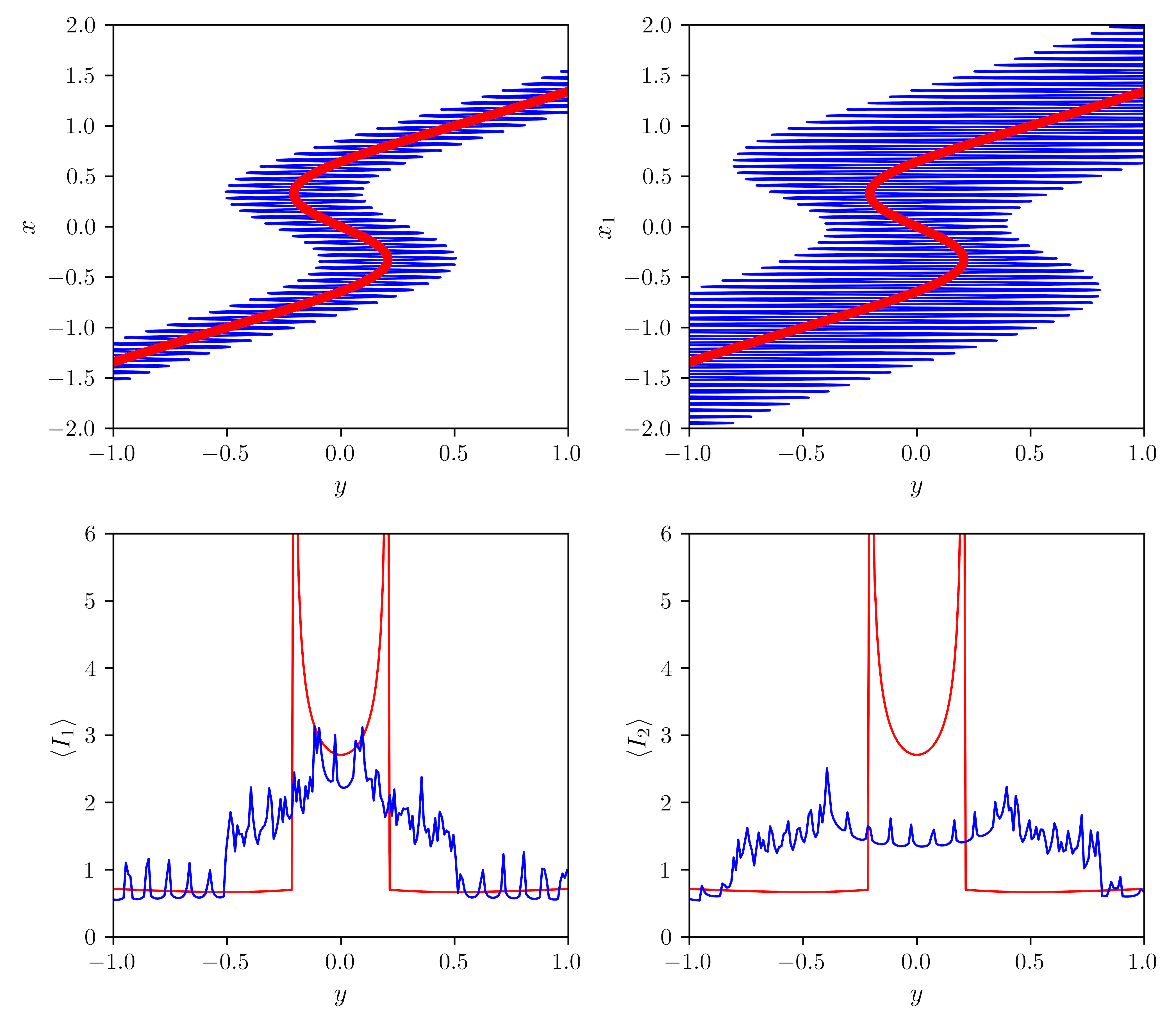}
    \caption{\label{fig:lens_map_intensity_profile} \textit{Top:} Lens map $y = \xi(x)$ for a one-dimensional Lorentzian lens before (red) and after (blue) the addition of substructure. Computed for the single-lens (left) and double-lens (right) cases. \textit{Bottom:} Corresponding time-averaged intensity profile for a discrete resolution limit $\Delta y = 0.01$, before (red) and after (blue) the addition of substructure. Computed for the single-lens (left) and double-lens (right) cases. All four plots are generated for lens parameters $\kappa_0 = 1$, $\kappa_1 = 15$, $\lambda = 10^{-2}$, and $D = 2$.}
\end{figure*}

Computing the intensity profile of the source in the geometric optics regime depends on the lens map.  In the absence of substructure, the lens map corresponding to scattering by a single, Lorentzian lens is
\begin{equation} \label{eqn:lens_map_unperturbed}
    y = \xi_0(x) \equiv x - \frac{2 \kappa_0 x}{(1 + x^2)^2} \, .
\end{equation}
This result is illustrated by the red curves in the upper panels of Fig. \ref{fig:lens_map_intensity_profile}, where we observe three discernible regions, symmetric about the center of the lens. Namely, we identify one triple-image region near the center, along with two single-image regions on either side. The transition from one region to the next is marked by one of the two turning points at $y_\pm = \xi_0(x_\pm)$, each of which corresponds to a solution to $\xi_0'(x_\pm) = 0$, where
\begin{equation} \label{eqn:derivative_lens_map_unperturbed}
    \xi_0'(x) = 1 - \frac{ 2 \kappa_0 (1 - 3 x^2)}{(1 + x^2)^3} \, .
\end{equation}
As we have seen, the intensity is related to inverse of the derivative of the lens map. Thus, the two source positions $y_\pm$ are the caustics where the magnification diverges. Concretely, they are located at
\begin{equation} \label{eqn:unperturbed_caustic_positions}
    y_\pm = x_\pm - \frac{2 \kappa_0 x_\pm}{(1 + x_\pm^2)^2} \, , \hspace{20pt} x_\pm = \pm \sqrt{\beta} \, ,
\end{equation}
where
\begin{equation} \label{eqn:beta}
    \beta = \sqrt[3]{4 \kappa_0 + 2 \kappa_0 \sqrt{2 \kappa_0 + 4}} + \sqrt[3]{4 \kappa_0 - 2 \kappa_0 \sqrt{2 \kappa_0 + 4}} - 1 \, .
\end{equation}
Note that Eq. \eqref{eqn:unperturbed_caustic_positions} only yields real solutions for  $\kappa_0 \geq 1/2$. When $\kappa_0 = 1/2$, only a single caustic is produced at the center $y_\pm = 0$. Thus, we restrict our attention to the regime where $\kappa_0 > 1/2$, such that the unperturbed lens exhibits exactly two caustics. Our goal, then, is to determine whether these two caustics may be effectively eliminated by the addition of substructure. In the single-lens case, the addition of this perturbation constitutes adding a term to the lens map, such that
\begin{equation} \label{eqn:lens_map_single_detail}
    \xi_1(x) = x - \frac{2 \kappa_0 x}{(1 + x^2)^2} + 2 \kappa_1 \lambda \cos(x / \lambda) \, .
\end{equation}
The derivative is given by
\begin{equation} \label{eqn:lens_map_derivative_single_detail}
    \xi_1'(x) = 1 - \frac{ 2 \kappa_0 (1 - 3 x^2)}{(1 + x^2)^3} - 2 \kappa_1 \sin(x / \lambda) \, .
\end{equation}
The double-lens case is more involved, since we recall that straightforward differentiation of the time delay in Eq. \eqref{eqn:time_delay_double} yields two different partial lens maps $x_2 = \xi_{2, 1}(x_1)$ and $y = \xi_{2, 2}(x_1, x_2)$, depending on whether differentiation is performed with respect to the parameter $x_1$ on the lens closest to the observer or with respect the parameter $x_2$ on the lens closest to the source, respectively. Upon substitution of the former into the latter, we obtain the overall lens map
\begin{equation} \label{eqn:lens_map_double_detail}
    \xi_2(x_1) = x_1 + 2 (1 + D) \kappa_1 \lambda \cos(x_1 / \lambda) - 2 \kappa_0 \frac{\Xi}{(1 + \Xi^2)^2} \, ,
\end{equation}
while its derivative takes on the more complicated form
\begin{eqnarray} \label{eqn:lens_map_derivative_double_detail}
    \xi_2'(x_1) &= &1 - 2 (1 + D) \kappa_1 \sin(x_1 / \lambda) \nonumber \\
    & &+ \, 2 \kappa_0 (1 - 2 \kappa_1 \sin(x_1 / \lambda)) \left( \frac{3 \Xi^2 - 1}{(1 + \Xi^2)^3} \right) \, ,\hspace{20pt}
\end{eqnarray}
where we have introduced the function $\Xi \equiv x_1 + 2 \kappa_1 \lambda \cos(x_1 / \lambda)$ for the sake of brevity. Note that, despite the added complexity in the double-lens case, the effect of adding substructure is qualitatively identical. In both cases, we observe that the addition of an oscillatory term in the lens potential results in the creation of a large number of additional stationary points of the lens map, as shown by the blue curves in the two upper panels of Fig. \ref{fig:lens_map_intensity_profile}. These additional stationary points also correspond to the new caustics in the intensity profile of the source, which replace the two caustics generated by the unperturbed lens. However, the new intensity peaks are significantly narrower than the original caustics, and so we distinguish them by referring to the former as ``microcaustics''.

The narrow width of these microcaustics is what enables them to be suppressed in the final intensity profile. When producing pulsar dynamic spectra, individual bursts must be averaged over a discrete, finite temporal resolution $\Delta t$. In addition to improving the signal to noise ratio, this averaging procedure is necessary to separate the scintillation-induced variations from the intrinsic pulse-to-pulse variations of the source. In our formalism, this method involves dividing the finite region of source positions into $N$ discrete bins, with width corresponding to a finite resolution limit $\Delta y$ and centers $y_k$ for $k \in \{1, \ldots, N\}$. In the end, we convert the raw intensity profile $I(y)$ into a time-averaged form:
\begin{equation} \label{eqn:time_averaged_intensity}
    \langle I \rangle_{y_k} = \frac{1}{\Delta y} \int_{y_k - \Delta y / 2}^{y_k + \Delta y / 2} I(y) \, dy \, .
\end{equation}
It is important to note that the source-position resolution $\Delta y$ is related to the temporal resolution $\Delta t$ by the formula
\begin{equation} \label{eqn:resolution_limit_conversion}
    \Delta y = \frac{v_p \Delta t}{\ell} \, ,
\end{equation}
where $v_p$ is the proper motion speed of the pulsar, and we recall that $\ell$ is the length scale used to convert from dimensional to dimensionless parameters. This relation indicates that we can consider the effect of averaging pulses over a finite temporal resolution $\Delta t$ as formally equivalent to introducing an effective finite source size $\Delta y$. This offers another way of understanding this mechanism of caustic suppression, since finite source effects are known to reduce the prominence of caustics in radio scattering \cite{goodman_fitting_2006, cordes_lensing_2017}.

In practice, both $\Delta t$ and $v_p$ will need to be specified on the basis of observational parameters. However, we relegate this consideration to Sec. \ref{sec:scintillation}. For the moment, consider this procedure for some arbitrary choice of the source position resolution limit $\Delta y$. The results of such a calculation are presented in the lower panels of Fig. \ref{fig:lens_map_intensity_profile}, which were produced for a resolution limit $\Delta y = 10^{-2}$, along with lens parameters $\kappa_0 = 1$, $\kappa_1 = 15$, $\lambda = 10^{-2}$, and (in the double-lens case) $D = 2$. Here, the bottom left panel corresponds to the single-lens case, while the bottom right panel corresponds to the double-lens case. In each plot, the blue curve represents the time-averaged intensity profile of the source following the addition of substructure, placed in contrast against the time-averaged intensity profile for the unperturbed lens, shown in red.  In both cases, although the effect of the background lens remains evident, the two sharp caustics of the background lens---in addition to the significant number of microcaustics produced by the perturbation itself---are suppressed. Crucially, the presence of substructure is both a necessary and sufficient condition for this suppression of caustics to occur: performing the same time-averaging procedure in the absence of substructure fails to remove the sharp peaks from the intensity profile. As such, this illustrative example suggests that the two caustics of the Lorentzian lens are fragile, such that introducing small-scale substructure is capable of eliminating them, even when confined to a thin screen lens.

\subsection{Width of Microcaustics} \label{subsec:width-microcaustics}

The results in Fig. \ref{fig:lens_map_intensity_profile} serve as a useful proof-of-concept, demonstrating that small-scale substructure can, in principle, suppress the caustics of larger scales. We now investigate what choices of the resolution limit $\Delta y$ and lens parameters $\kappa_1$, $\lambda$, and $D$ will result in this effect. Identifying these regions of the parameter space will shed light on the particular substructure characteristics needed to explain the absence of caustics in our observations of pulsar scintillation, if a purely refractive picture is adopted.

Unfortunately, the direct calculation of the time-averaged intensity profile used to produce Fig. \ref{fig:lens_map_intensity_profile} is computationally expensive, requiring a high-precision numerical inversion of the lens map in order to sufficiently resolve the shape of individual microcaustics. As such, performing this calculation for a large number of points in the $(\kappa_1, \lambda)$-parameter space is not generally feasible. We thus adopt a semi-analytic approach. By approximating the time delay in the vicinity of a microcaustic, we apply the stationary-phase approximation to directly solve the Kirchhoff-Fresnel integral in this region. This yields an analytic expression for the width of the microcaustic in question, as a function of its position on the lens, as well as the substructure parameters $\kappa_1$, $\lambda$, and (in the double-lens case) $D$. The latter are defined at any point of the parameter space, while the former may be identified by computing the roots of the derivative of the lens map. In this manner, our computationally expensive numerical inversion problem has been reduced to a simple root-finding problem.

We now turn to an explicit calculation of the microcaustic width. In the interest of brevity, we provide details only for the single-lens case; the double-lens case is analogous. Let $y_*$ denote the source position of a microcaustic, and let $x_*$ denote the lens position of the corresponding image, such that $y_* = \xi_1(x_*)$. We expand the time delay near $x_*$. Keeping only the higher-order terms, we obtain
\begin{eqnarray} \label{eqn:time_delay_expansion_initial}
    T_1(x, y) &\approx &T_1(x_*, y) + (x - x_*) \partial_x T_1(x_*, y) \nonumber \\
    & &+ \, \frac{(x - x_*)^3}{6} \partial_x^3 T_1(x_*, y) \, ,
\end{eqnarray}
where, to eliminate the square term, we have used the fact that $\partial_x^2 T_1(x_*, y) = \xi_1'(x_*) = 0$, since $x_*$ falls on a caustic by construction. From here, we know that $\partial_x T_1(x_*, y) = \xi_1(x_*) - y = y_* - y$ and $\partial_x^3 T_1(x_*, y) = \xi_1''(x_*)$. Applying these results, we obtain
\begin{equation} \label{eqn:time_delay_expansion_final}
    T_1(x, y) \approx T_1(x_*, y) - \overline{x} \overline{y} + \frac{\overline{x}^3}{3q} \, ,
\end{equation}
where for simplicity we have defined $\overline{x} \equiv x - x_*$ and $\overline{y} \equiv y - y_*$, as well as the parameter $q \equiv 2 /\xi_1''(x_*)$. Consequently, the single-lens Kirchhoff-Fresnel integral from Eq. \eqref{eqn:kirchhoff_fresnel_single} becomes
\begin{equation} \label{eqn:kirchhoff_fresnel_single_near_caustic}
    F_1(y) = \sqrt{\frac{\nu}{2 \pi i}} \int_{-\infty}^\infty \exp \left\{ i \nu \left[ - \overline{x} \overline{y} + \frac{\overline{x}^3}{3q} \right] \right\} \, d\overline{x} \, ,
\end{equation}
where we have dropped the constant $T_1(x_*, y)$ from the exponent since it only adds an overall phase to the wave field and therefore has no impact on the intensity. Eq. \eqref{eqn:kirchhoff_fresnel_single_near_caustic} admits an exact analytic solution in the form of an Airy function:
\begin{equation} \label{eqn:wavefield_single_near_caustic}
    F_1(y) = \sqrt{- 2 \pi i I_*} \mathrm{Ai} \left( - \overline{y} / Y \right) \, ,
\end{equation}
where, following \citet{nakamura_wave_1999}, we have defined $I_* \equiv (\nu q^2)^{1/3}$ and $Y \equiv (\nu^2 q)^{-1/3}$. In the vicinity of the caustic, the intensity profile takes the form
\begin{equation} \label{eqn:intensity_single_near_caustic}
    I_1(y) = 2 \pi I_* \mathrm{Ai}^2(- \overline{y} / Y) \, .
\end{equation}
However, in the regime of geometric optics which concerns us here, $\nu$ is large, and thus Eq. \eqref{eqn:kirchhoff_fresnel_single_near_caustic} may be solved instead by applying a stationary phase approximation. As we shall see, this approach yields a much simpler form for the intensity, from which the caustic width can be read off almost immediately. 

\begin{figure}[t]
\includegraphics[width=\linewidth]{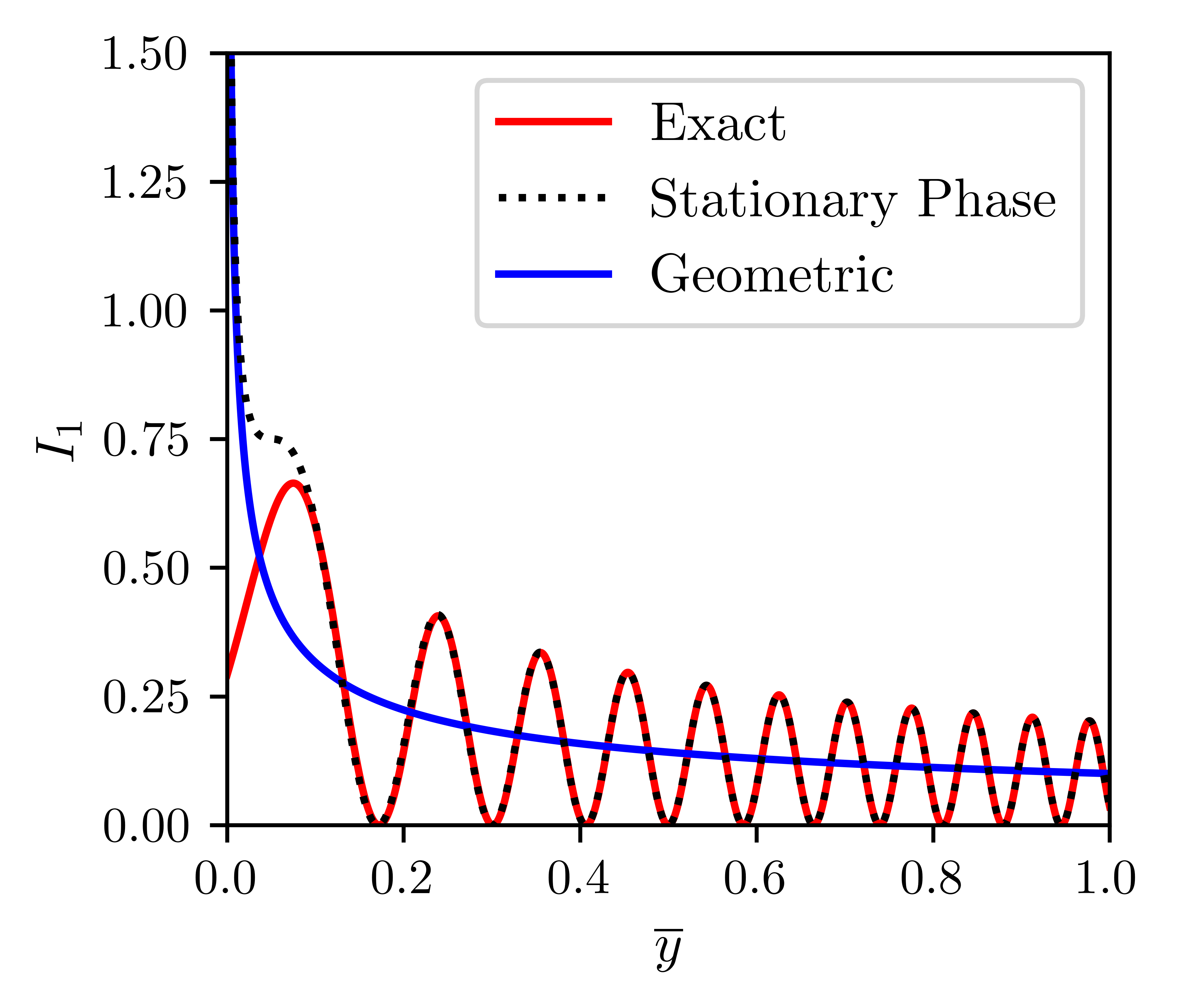}
\caption{\label{fig:intensity_regimes_near_caustic} Intensity profile near a microcaustic in the single-lens case, following a power expansion in its vicinity. Computed using the Airy function representation (solid red), using the stationary phase approximation (dotted black), and in the limit of geometric optics (solid blue). Plot generated for parameters $\nu = 500$ and $q = 10^{-2}$.}
\end{figure}

We begin by noting that the function in the exponent of Eq. \eqref{eqn:kirchhoff_fresnel_single_near_caustic} is
\begin{equation} \label{eqn:stationary_phase_function}
    f(\overline{x}) = - \overline{x} \overline{y} + \frac{\overline{x}^3}{3q} \, .
\end{equation}
The stationary points are those with $f'(\overline{x}) = 0$, which in this case gives two stationary points, namely $\overline{x}_\pm = \pm \sqrt{q \overline{y}}$. In general, these stationary points may be real or imaginary, depending on the signs of $q$ and $\overline{y}$. Each of these cases must be treated separately. However, since we are only interested in estimating the overall width of the microcaustic, it suffices for our purposes to assume that $q \overline{y} > 0$, which necessarily holds on exactly one side of the microcaustic. From here, it is straightforward to compute $f(\overline{x}_\pm) = \mp 2 \sqrt{q} \overline{y}^{3/2} / 3$ and $f''(\overline{x}_\pm) = \pm 2 \sqrt{\overline{y} / q}$. Thus, in accordance with the stationary phase approximation, the Kirchhoff-Fresnel integral is dominated by two contributions, which we denote $\mathcal{F}_{1, \pm}$. These are given by
\begin{equation} \label{eqn:stationary_phase_contributions_integral}
    \mathcal{F}_{1, \pm} = \sqrt{\frac{\nu}{2 \pi i}} \exp(i \nu f(\overline{x}_\pm)) \int_{-\infty}^\infty d\overline{x} \, \exp \left( i \nu f''(\overline{x}_\pm) \frac{\overline{x}^2}{2} \right) \, .   
\end{equation}
After substituting the relevant function and performing the integral, we obtain
\begin{equation} \label{eqn:stationary_phase_contributions}
    \mathcal{F}_{1, \pm} = \exp \left( \mp i \nu \frac{2}{3} \sqrt{q} \overline{y}^{3/2} \right) \left( \frac{q}{4 \overline{y}} \right)^{1/4} e^{- i (1 \mp 1) \pi / 4} \, .
\end{equation}
Summing these contributions coherently, we obtain the following result for the stationary phase approximation of the intensity profile in the vicinity of the microcaustic:
\begin{equation} \label{eqn:stationary_phase_intensity_near_caustic}
    I_1(y) \approx 2 \sqrt{\frac{q}{\overline{y}}} \cos^2 \left(\frac{2}{3} \nu \sqrt{q} \overline{y}^{3/2} - \frac{\pi}{4}\right) \, . 
\end{equation}
Crucially, this result indicates that the intensity profile is bounded above by an envelope $2 \sqrt{q / \overline{y}}$, from which we can estimate a caustic width $\sim 4 |q|$. However, given that we are working in the geometric optics regime, it is more appropriate to sum the contributions in Eq. \eqref{eqn:stationary_phase_contributions} incoherently. This yields
\begin{equation} \label{eqn:geometric_optics_intensity_near_caustic}
    I_1(y) \approx \frac{1}{2} \sqrt{\frac{q}{\overline{y}}} + \frac{1}{2} \sqrt{\frac{q}{\overline{y}}} = \sqrt{\frac{q}{\overline{y}}} \, ,
\end{equation}
which differs from the envelope of Eq. \eqref{eqn:stationary_phase_intensity_near_caustic} by an overall factor of $2$. For illustrative purposes, the intensity profile in the vicinity of the caustic, computed using the exact, stationary phase, and geometric optics solutions of Eqs. \eqref{eqn:intensity_single_near_caustic}, \eqref{eqn:stationary_phase_intensity_near_caustic}, and \eqref{eqn:geometric_optics_intensity_near_caustic}, are represented by the solid red, dotted black, and solid blue curves in Fig. \ref{fig:intensity_regimes_near_caustic}, respectively. These results are analogous to those for the case of a two-dimensional screen, as computed in e.g., Ref. \cite{nakamura_wave_1999}.

For our purposes, we proceed with the geometric optics result, as it is most suited to the regime in which we perform our calculations. As such, by inspection, recalling that $q \equiv 2 / \xi_1''(x_*)$, we can explicitly write down the width of the microcaustic for the single-lens case:
\begin{equation} \label{eqn:microcaustic_width_single}
    \mathcal{W}_1 = \frac{2}{|\xi_1''(x_*)|} \, .
\end{equation}
The double-lens case yields an equivalent result, namely
\begin{equation} \label{eqn:microcaustic_width_double}
    \mathcal{W}_2 = \frac{2}{|\xi_2''(x_*)|} \, .
\end{equation}
These results allow for a straightforward computation of the width of the microcaustics using positions $x_*$ that may be identified by simply computing the roots of $\xi_1'$ and $\xi_2'$ using Eqs. \eqref{eqn:lens_map_derivative_single_detail} and \eqref{eqn:lens_map_derivative_double_detail} in the single- and double-lens cases, respectively. Crucially, these expressions for the width encode a dependence on the substructure parameters $\kappa_1$, $\lambda$, and (in the double-lens case) $D$. As such, they enable us to directly investigate how the width of microcaustics---and, thus, the ability to suppress caustics---varies across the substructure parameter space. 

\section{Interstellar scintillation} \label{sec:scintillation}

The preceding is a theoretical investigation of the conditions under which caustics can be suppressed in one- and two-screen refractive optics. Adding caustics on smaller scales (so-called ``microcaustics") can counterintuitively result in the suppression of background caustics if the width of the microcaustics falls below some smoothing scale due to finite source effects or finite temporal resolution. Our goal in this section is to relate these conditions to physical parameters in the ISM in the context of pulsar scintillation.

Although the parameters of interest will vary significantly for different pulsars and lines of sight, we adopt some fiducial values here for the purposes of illustration. First, we consider a lens scale of $\ell = 1\,{\rm au}$, which sets the width of the background lens. This choice is motivated by the fact that ESEs, which are known to form caustics, arise from ${\rm au}$-scale structure in the ISM \cite{fiedler_extreme_1987, romani_radio_1987, clegg_gaussian_1998}. Likewise, astrometric studies of scintillating pulsars exhibiting inverted arclets resolve isolated images with $\sim {\rm au}$ transverse separations \citep[e.g.][]{brisken_100_2010, chen_transient_2025}. As discussed previously, the dynamic spectra of scintillating pulsars are formed by averaging pulses over a finite time resolution $\Delta t$, to suppress the intrinsic pulse-to-pulse variations. Eq. \eqref{eqn:resolution_limit_conversion} relates the time resolution to an effective spatial resolution $\Delta y$, which is the (dimensionless) distance in the lens plane that the source---moving at a relative velocity $v_p$---moves in a time $\Delta t$. We select values for these parameters informed by two recent surveys of pulsar scintillation arcs: Refs. \cite{stinebring_scintillation_2022} and \cite{main_thousand_2023}. Both surveys adopt $\Delta t = 10$ s as the temporal resolution limit, consistent with similar studies \cite{main_measuring_2020, mall_modelling_2022}. Thus, we adopt this value as well. The proper motions and observer-to-source distances reported in these surveys differ significantly between pulsars. Here, we adopt a fiducial proper motion $v_p = 100$ km s$^{-1}$. In addition to the two aforementioned surveys, this choice is consistent with an earlier analysis of a catalog of $233$ pulsar proper motions, which reported a mean one-dimensional speed of $152 \pm 10$ km s$^{-1}$ at 68\% confidence \cite{hobbs_statistical_2005}. Likewise, we select a distance parameter $\overline{d} = 0.8$ kpc, computed under the assumption that the background lens is located midway between the source and the observer. Finally, we conservatively select a frequency range that encompasses the values of both surveys, namely $340$ MHz $\leq \omega \leq 1712$ MHz. For clarity, these choices are summarized in Table \ref{tab:observational_parameters}.

\begin{table}[t]
\caption{\label{tab:observational_parameters}
Fiducial selection of observationally-informed values of key pulsar scintillation parameters.}
\begin{ruledtabular}
\begin{tabular}{cccc}
Quantity & Stinebring \textit{et al.}\footnotemark[1] & Main \textit{et al.}\footnotemark[2] & Chosen Value \\
\hline
$\Delta t$ (s) & 10 & 10 & 10 \\
$v_p$ (km s$^{-1}$) & 24.6--962.6 & 40--733 & 100\\
$\overline{d}$ (kpc) & 0.080--0.78 & 0.041--0.99 & 0.8\\
$\omega$ (MHz)& 340--1470 & 856--1712& 340--1712\\
\end{tabular}
\end{ruledtabular}
\footnotetext[1]{\cite{stinebring_scintillation_2022}}
\footnotetext[2]{\cite{main_thousand_2023}}
\end{table}

We can now reintroduce appropriate dimensions into the relevant physical quantities. This primarily amounts to translating the microcaustic widths into temporal equivalents:
\begin{equation} \label{eqn:temporal_microcaustic_width}
    \mathcal{W}_1^{(t)} = \frac{\ell}{v_p} \mathcal{W}_1 \, , \hspace{20pt} \mathcal{W}_2^{(t)} = \frac{\ell}{v_p} \mathcal{W}_2 \, ,
\end{equation}
for the single- and double-lens cases, respectively. The convergence parameters $\kappa_0$ and $\kappa_1$ remain dimensionless under this transformation, and so too does the double-lens distance parameter $D$. In contrast, the substructure scale $\lambda$ expectedly takes on dimensions of length. We denote this new dimensional parameter by $\hat{\lambda} \equiv \ell \lambda$, commensurate with encoding the scale of substructure on a lens parametrized by $\hat{x} \equiv \ell x$. With these conventions in mind, we may now turn to assessing how the ability to eliminate caustics depends on the characteristics of the lens substructure.

\begin{figure*}[t]
    \includegraphics[width=\linewidth]{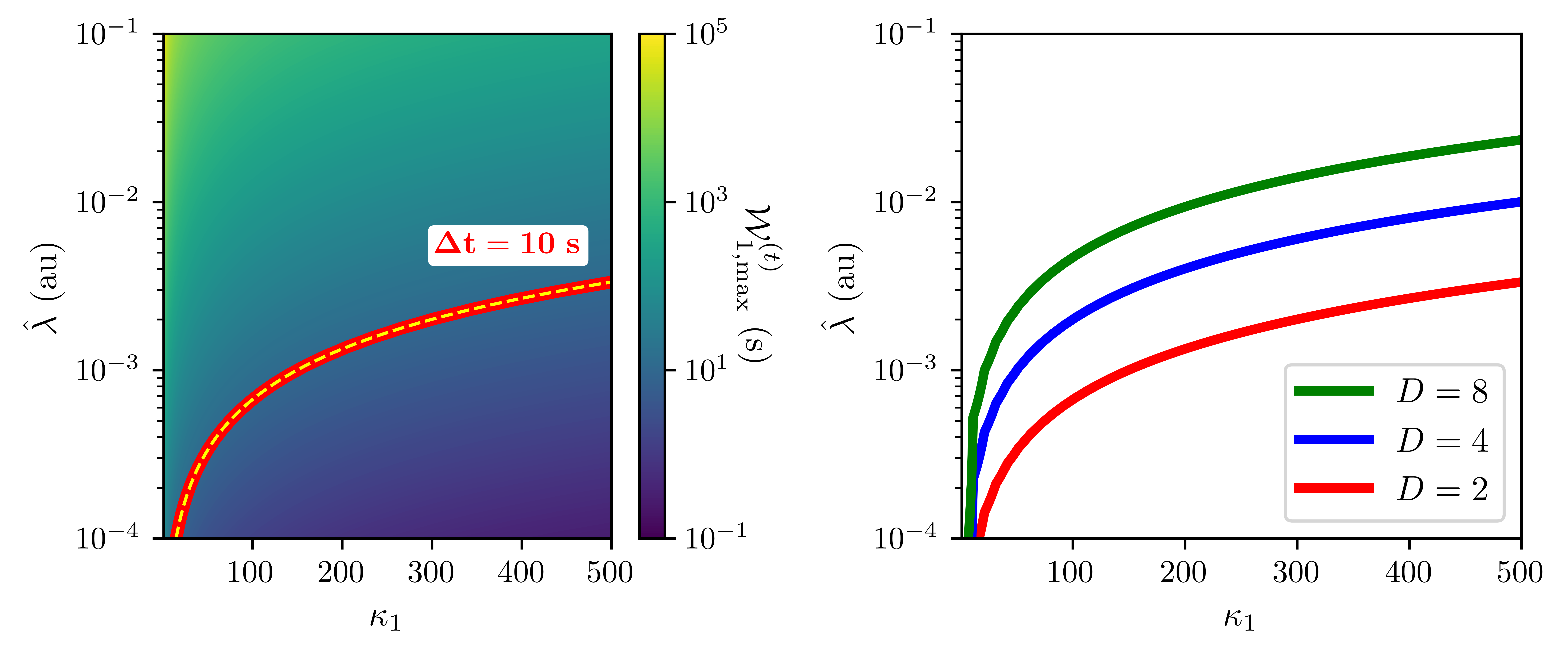}
    \caption{\label{fig:microcaustic_width_contour} \textit{Left:} Contour plot of the single-lens maximal temporal microcaustic width $\mathcal{W}^{(t)}_{1,\mathrm{max}}$ on the $(\kappa_1, \hat{\lambda})$ substructure parameter space. The caustic suppression region lies below the $\mathcal{W}^{(t)}_{1,\mathrm{max}} = \Delta t$ contour line (solid red). The analytical approximation $\hat{\lambda} = (v_p \Delta t) \kappa_1$ for this contour line is also shown (dashed yellow). \textit{Right:} Contour lines corresponding to the equality of double-lens maximal temporal microcaustic width and the temporal resolution limit, $\mathcal{W}_{2, \max}^{(t)} = \Delta t$, plotted on the $(\kappa_1, \hat{\lambda})$ substructure parameter space. Computed for values several values of $D$ between $2$ and $8$. In each case, the caustic suppression region is the portion of the parameter space lying below the contour line. Both plots are generated for the fiducial background lens convergence $\kappa_0 = 1$.}
\end{figure*}

In particular, for any choice of the substructure parameters $\kappa_1$, $\hat{\lambda}$, and (in the double-lens case) $D$, the locations of microcaustic images on the lens closest to the observer may be determined by identifying the roots of the derivative of the lens map, given by Eqs. \eqref{eqn:lens_map_derivative_single_detail} and \eqref{eqn:lens_map_derivative_double_detail} for the single- and double-lens cases, respectively. We compute the temporal width of the microcaustics (Eqs. \eqref{eqn:microcaustic_width_single}, \eqref{eqn:microcaustic_width_double}, and \eqref{eqn:temporal_microcaustic_width}) for each image. For our purposes, we are interested in the maximal width of all the microcaustics formed. Thus, we assign to each point in the parameter space this single value, which we denote as $\mathcal{W}_{1, \max}^{(t)}$ and $\mathcal{W}_{2, \max}^{(t)}$ in the single- and double-lens cases, respectively. The parameter space may then be partitioned into two regions, depending on whether the maximal temporal microcaustic width falls above or below the temporal resolution limit $\Delta t$. If the temporal widths of the microcaustics fall below the temporal resolution of the observations, all caustics (including the intrinsic caustics of the background lens) are suppressed. In this case, as shown in the illustrative example of Fig. \ref{fig:lens_map_intensity_profile}, the microcaustics are too narrow to be resolved and thus the time-averaged intensity profile does not exhibit sharp, bright peaks. As a result, the quantities $\mathcal{W}_{1, \max}^{(t)}$ and $\mathcal{W}_{2, \max}^{(t)}$ allow us to directly identify which choices of the parameters $\kappa_1$, $\hat{\lambda}$, and $D$ allow for caustics to manifest or be suppressed. 

The left panel of Fig. \ref{fig:microcaustic_width_contour} shows a contour plot for the maximum microcaustic width over the $(\kappa_1, \hat{\lambda})$ parameter space for the single-lens case. We observe that the contour plot generally exhibits a smooth structure, and most importantly that $\mathcal{W}_{1, \max}^{(t)}$ may be reduced either by increasing the substructure convergence $\kappa_1$ or by decreasing the substructure scale $\hat{\lambda}$. In red, we also plot a contour line corresponding to the observationally-informed value of the temporal resolution limit $\Delta t = 10$ seconds. Importantly, we observe that this line exhibits a smooth, well-defined structure, which is very well-approximated by the direct proportionality relation
\begin{equation} \label{eqn:contour_line_analytic}
    \hat{\lambda} = (v_p \Delta t) \kappa_1 \, ,
\end{equation}
particularly within the relevant regime $\kappa_1 \gg 1$ and $\hat{\lambda} \ll 1\,{\rm au}$.\footnote{A derivation of this approximation may be found in Appendix \ref{app:analytic_countour_line}.}
The caustics of the background lens are destroyed by the addition of substructure with parameters lying below this curve. This effect materializes for a large number of choices for $\kappa_1$ and $\hat{\lambda}$. In particular, we find that, for a single lens of size $\ell = 1$ au, caustics may be suppressed for an arbitrarily large or small substructure scale, assuming that a sufficiently large value of the convergence $\kappa_1$ is also selected.

For completeness, we also perform this calculation in the double-lens case. Here, for a fixed choice of the parameter $D$, the resulting contour line is qualitatively identical to that for scattering by a single lens. This is shown clearly in the right panel of Fig. \ref{fig:microcaustic_width_contour}, for a sampling of values of $D$ ranging from $2$ to $8$, which is generally consistent with recent observations of pulsar double-lensing in the ISM (e.g., Ref. \cite{zhu_pulsar_2023}). Therefore, once again, the regime in which caustics can be eliminated constitutes a large portion of the parameter space. However, we observe that the maximal microcaustic width is also sensitive to changes in the parameter $D$: increasing $D$ (for example, by reducing the distance between the two lenses) results in a smaller value for $\mathcal{W}_{2, \max}^{(t)}$. This effectively results in the contour line corresponding to the temporal resolution limit $\Delta t$ being shifted upwards in the $(\kappa_1, \hat{\lambda})$ parameter space. Ultimately, this fact suggests that increasing the value of $D$ allows for caustics to be suppressed within a larger region of the parameter space.

\begin{figure}[t]
    \includegraphics[width=\linewidth]{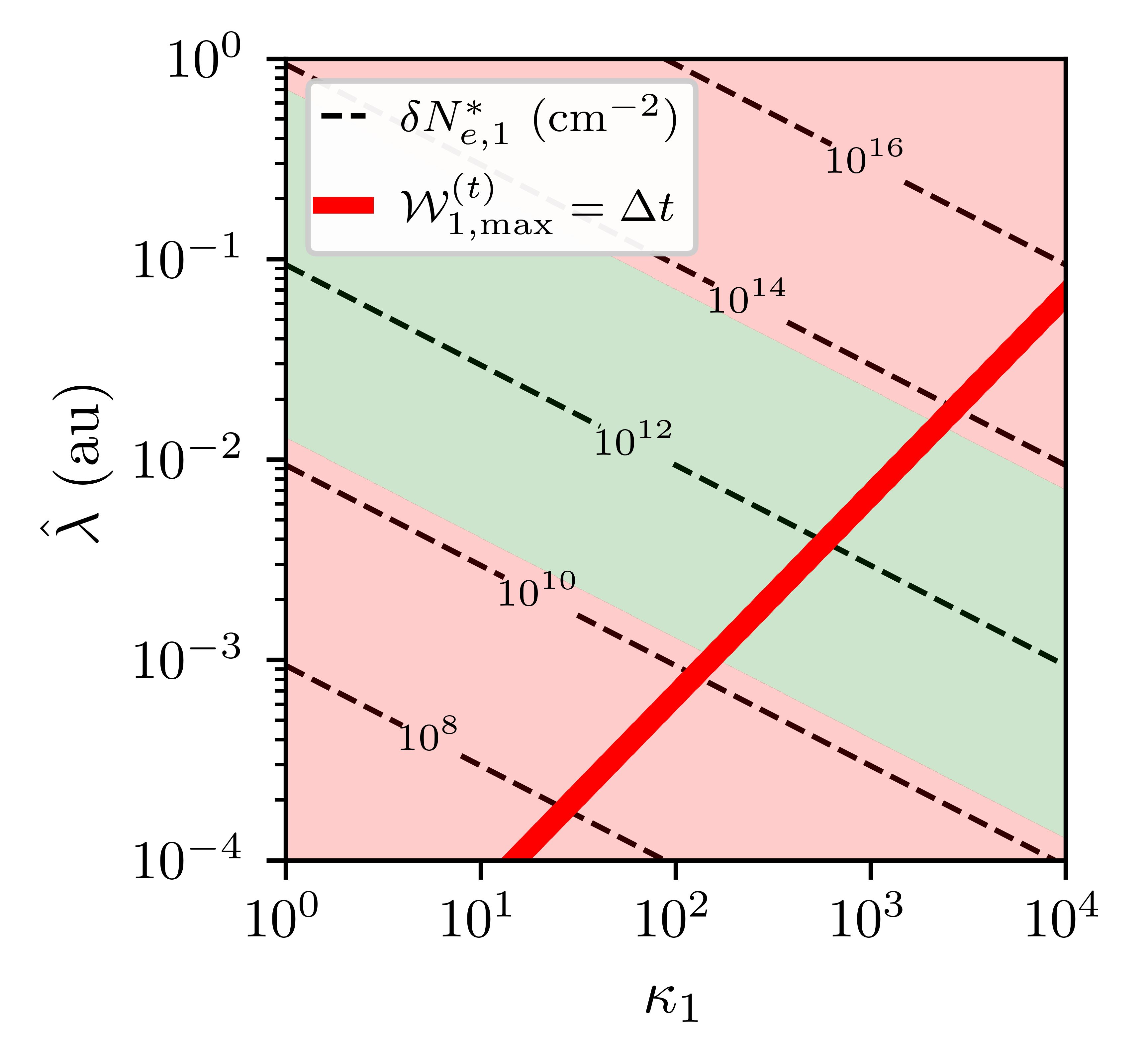}
    \caption{\label{fig:electron_density_contours} Lines of constant excess electron column density amplitude $\delta N_{e,1}^*$ (dashed black) in comparison with the $\mathcal{W}^{(t)}_{1,\mathrm{max}} = \Delta t$ contour line (solid red) on the $(\kappa_1, \hat{\lambda})$ parameter space for the single-lens case. Plot generated for the fiducial background lens convergence $\kappa_0 = 1$ and observing frequency $\omega = 1\,\rm{ GHz}$. The off-limits regions (shaded red) correspond to parameter space constraints. The lower red region is excluded as it lies beneath the intermediate regime $\epsilon_1 \sim 1$, and thus cannot be accurately treated using geometric optics. The upper red region is excluded due to the perturbative substructure condition $2 \kappa_1 \lambda^2 \lesssim \kappa_0$ for our fiducial value $\kappa_0 = 1$. Caustic suppression occurs within the portion of the central band region (shaded green) that lies below the $\mathcal{W}^{(t)}_{1,\mathrm{max}} = \Delta t$ contour line.}
\end{figure}

We can make these results even more concrete by considering the relation between the substructure parameters $\kappa_1$ and $\hat{\lambda}$ and the amplitude of the excess electron column density $\delta N_e^*$. In the single-lens case, using Eq. \eqref{eqn:substructure_params_electron_density}, we can plot lines of constant $\delta N_{e,1}^*$ on the $(\kappa_1, \hat{\lambda})$ parameter space, allowing us to visualize the range of excess electron column densities that enable the suppression of radio caustics. This is shown clearly in Fig. \ref{fig:electron_density_contours}, in comparison with the $\mathcal{W}_{1,\max}^{(t)} = \Delta t$ contour line in red. This plot demonstrates that for a fixed value of the excess electron column density, the condition for caustic suppression imposes a clear upper bound on the scale of substructure $\hat{\lambda}$. Caustics may only be suppressed for values of $\hat{\lambda}$ that lie below this limit, though the limit itself may be increased by selecting a greater value for the fixed electron density. Thus, for instance, fixing $\delta N_{e, 1}^* \sim 10^{10}\,{\rm cm^{-2}}$ enforces an upper bound $\hat{\lambda} \lesssim 10^{-3}\,{\rm au}$ on the scale of substructure. By contrast, fixing $\delta N_{e, 1}^* \sim 10^{13}\,{\rm cm^{-2}}$ allows for an order of magnitude larger upper bound on the substructure scale, namely $\hat{\lambda} \lesssim 10^{-2}\,{\rm au}$.

The double-lens case is slightly more complicated. Recall from Eq. \eqref{eqn:substructure_params_electron_density_double} that the relation between the substructure parameters and the excess electron column density amplitude $\delta N_{e,2}^*$ differs from the single-lens case in a leading factor $1 / D (D + 1)$. This suggests that in the regime $D > 1$, any given point in the $(\kappa_1, \hat{\lambda})$ parameter space is associated with a greater value of $\delta N_{e,2}^*$. On the other hand, in the regime $D < 1$, the same point yields a lesser excess column density. This difference can be quite dramatic: for instance, choosing $D = 10$ results in an amplitude $\delta N_{e,2}^*$ more than two orders of magnitude greater than its single-lens equivalent $\delta N_{e,1}^*$, while choosing $D = 0.1$ conversely produces an amplitude two orders of magnitude smaller. However, in at least the regime $D > 1$, this effect is considerably (though not entirely) mitigated by the upward shift in the $\mathcal{W}^{(t)}_{2,\mathrm{\max}} = \Delta t$ contour line shown in Fig. \ref{fig:microcaustic_width_contour}. Consequently, for a fixed value of the electron column density amplitude $\delta N_{e, 2}^*$, increasing the value of $D$ results in only a very modest decrease in the upper limit of the substructure scale $\hat{\lambda}$. However, as in the single-lens case, this limit may be altered rather drastically by changing the fixed value of the electron density. As such, these findings suggest that, in the double-lens case, reducing the inter-lens spacing (and therefore increasing the parameter $D$) does not have a significant effect on the propensity for caustic destruction.

\subsection{Parameter Space Constraints} \label{subsec:parameter_space_constraints}

Taken at face value, Fig. \ref{fig:microcaustic_width_contour} suggests that caustics may be suppressed by the addition of substructure with arbitrarily large values of $\hat{\lambda}$ if $\kappa_1$ is chosen to be sufficiently large as well. However, some physical considerations impose additional constraints on the relevant parameter space. First and foremost, our analysis in Sec. \ref{sec:geometric-optics} explicitly is limited to the regime of geometric optics. This assumption allows us to not only compute the intensity profile of the source, but also to identify the locations of microcaustics on the lens and calculate their width. The separation between the regimes of geometric and wave optics is governed by the parameter $\epsilon$ (Eqs. \eqref{eqn:epsilon_single} and \eqref{eqn:epsilon_double} for the single- and double-lens cases, respectively). In particular, the regime of geometric optics is associated with the condition $\epsilon \gg 1$, while that of wave optics is defined by the condition $\epsilon \ll 1$. The additional restriction to geometric optics precludes a large portion of the $(\kappa_1, \hat{\lambda})$ parameter space. We consider the portion of the parameter space where $\epsilon \lesssim 1$ to be off-limits for the purposes of our present analysis. For the single-lens case, this restriction is illustrated in both panels of Fig. \ref{fig:electron_density_contours}, represented by the lower region shaded in red. Incidentally, the defining boundary of this region lies along a line of constant $\delta N_{e, 1}^*$. Therefore, the necessary restriction to the geometric optics regime effectively imposes a lower bound on the excess electron column density associated with the substructure. More generally, as anticipated, given a fixed value for the lens convergence $\kappa_1$, this bound prevents us from inferring that caustic suppression can occur for arbitrarily small values of $\hat{\lambda}$.

We can also impose an upper bound on the excess electron column density. Recall that another assumption of our analysis is that the addition of substructure onto the Lorentzian lens constitutes a \textit{perturbation} to the lens potential. Upon inspecting Eqs. \eqref{eqn:single_background_lens_potential}--\eqref{eqn:single_perturbation_lens_potential} and \eqref{eqn:lens_potential_double_1}--\eqref{eqn:lens_potential_double_2}, it is clear that this condition at the very least requires $2 \kappa_1 \hat{\lambda}^2  \lesssim \kappa_0$ or $2 D \kappa_1 \hat{\lambda}^2  \lesssim \kappa_0$ in the single- and double-lens cases, respectively. In particular, then, for our fiducial value of the background lens convergence $\kappa_0 = 1$, the upper bound on $\hat{\lambda}$ scales as $1/\sqrt{\kappa_1}$. Consequently, this condition indicates that $\hat{\lambda}$ may not be increased arbitrarily for a fixed value of $\kappa_1$. For the single-lens case, the off-limits region associated with this restriction is illustrated by the upper red region in both panels of Fig. \ref{fig:electron_density_contours}. Once again, the boundary of this part of the parameter space coincides with a line of constant $\delta N_{e,1}^*$, thereby defining an upper bound on the excess electron column density associated with the addition of substructure.

Despite these restrictions, caustics may still be suppressed within a considerable portion of the parameter space, represented in Fig. \ref{fig:electron_density_contours} by the part of the central green region lying below the $\mathcal{W}^{(t)}_{1, \mathrm{max}}$ contour line. The existence of such a region supports the possibility that the lack of detection of caustics in pulsar scintillation observations is nevertheless fully consistent with an intermittent, refractive scattering picture. Moreover, if this picture is adopted, then we can make place physical bounds on the column density of the finer-scale structure. For the case of a single, au-scale lens with observing frequency $\omega = 1 \,\rm{ GHz}$, as illustrated in Fig. \ref{fig:electron_density_contours}, the amplitude of the excess electron column density must lie approximately within a range: $10^{10}\,{\rm cm}^{-2} \lesssim \delta N_{e,1}^* \lesssim 10^{14}\,{\rm cm}^{-2}$. Naturally, this range may be moderately widened or narrowed by tuning the observing frequency between our observationally-informed bounds $340\,\rm{ MHz} \leq \omega \leq 1712\,\rm{ MHz}$. Our parameter space restrictions also impose an upper limit on the substructure scale, $\hat{\lambda} \lesssim 10^{-2}\,{\rm au}$. If we further assume that the density perturbations are spherical, so that the 3D volume density $n_{e,1}$ is related to the column volume density by $N_{e,1} \sim \hat{\lambda} \, n_{e,1}$, then we also obtain a lower limit on the former, namely $\delta n_{e,1}^* \gtrsim 1\,\rm{ cm}^{-3}$, which is at least an order of magnitude greater than that of the warm ionized medium \cite{Haffner2009RvMP...81..969H, Fierre2001RvMP...73.1031F}. Therefore, inasmuch as the data admits a purely refractive, intermittent view of scintillation, the fact that radio caustics are absent from our observations has direct implications for the characteristics of small-scale structure within the discrete, intermittent lenses in the ISM. Namely, treating the absence of caustics within this intermittent picture allows us to draw precise conclusions concerning physical quantities such as the electron density and length scales associated with lens substructure.

\subsection{Single-pulse Statistics} \label{sec:pulse_statistics}

As we have now described, caustics may be suppressed in a purely geometric/refractive lensing paradigm. This effect arises due to the finite time resolution of observations which smooths out small-scale caustics. If one could achieve arbitrarily fine time resolution, the caustics would re-emerge. In particular, \textit{if} scintillation is predominantly due to intermittent refractive scattering, and \textit{if} the absence of caustic signatures in observations is due to the effect we have described, then we would expect caustics to be exhibited in the magnifications of individual pulses, which instantaneously sample the lens. The chief difficulty in confirming this picture lies in our ability to disentangle any supposed microcaustics from the intrinsic pulse-to-pulse variability of the source. 

The plausibility of this picture is supported by observations of plasma lensing in Black Widow pulsars. For example, individual pulses exhibit large magnifications in the pulsars B1957+20 and J2051-0827, as the pulses are plasma lensed by the outflow of the pulsar companion \cite{main_pulsar_2018, lin_discovery_2021, lin_plasma_2022}. The large variability in the pulse-to-pulse brightness occurs on $\sim$millisecond time scales, well below typical resolution limits of scintillating pulsar dynamic spectra. In both cases, observations collected throughout the range of orbital motion enable the intrinsic pulse-to-pulse variability of the source to be distinguished from any plasma lensing effects due to the companion outflow. Most notably, the number of bright pulses (i.e., pulses brighter than the mean by more than an order of magnitude) increases as the pulsar is eclipsed by its companion. We interpret these bright pulses as magnified by caustics of the companion outflow. Analogous results have also been reported for the binary pulsar B1744-24A \cite{bilous_unusually_2019}. Notably, if these caustics were produced by scattering in the ISM, they would be too narrow to be resolved by the time-averaged dynamic spectra.

\begin{figure}[t]
\includegraphics[width=\linewidth]{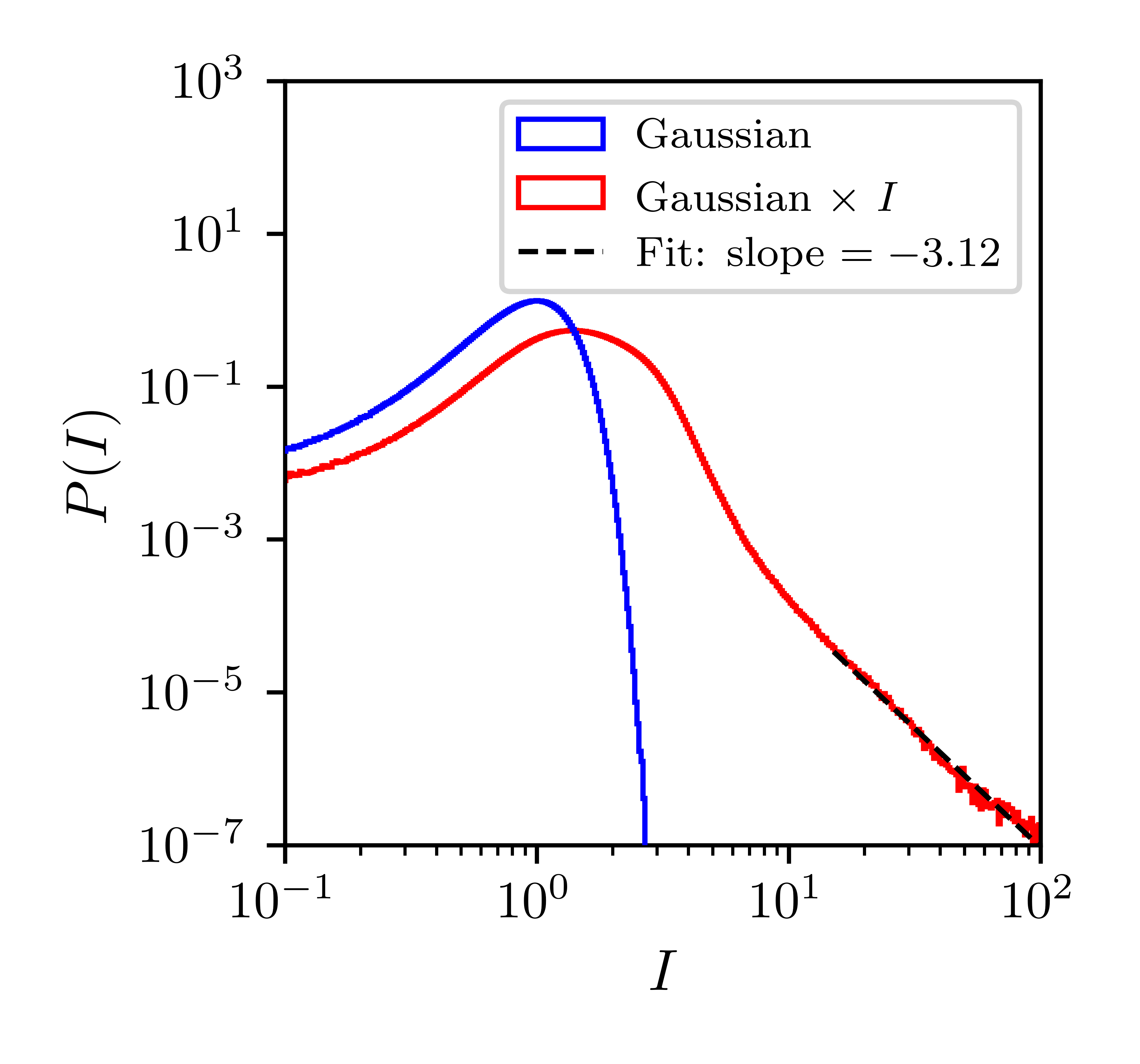}
\caption{\label{fig:intensity_histogram_caustics} Intensity histogram illustrating the distribution of magnification for an unlensed source taken to be Gaussian (blue) and for an identical source after scattering by a single, perturbed Lorentzian lens (red). The lensed distribution exhibits a more pronounced tail, which is closely approximated by an inverse cube fit.}
\end{figure}

In the case of interstellar scintillation, the unlensed (intrinsic) pulse brightness distribution cannot generally be inferred. Nevertheless, refractive caustics exhibit universal characteristics which may enable the presence of caustics in the brightness distributions of scintillating pulsars to be distinguished. The magnification distribution of fold caustics obeys a universal inverse cube law \cite{narayan_magnification_1993}. That is to say, the probability density associated with regions of high magnification scales according to
\begin{equation} \label{eqn:inverse_cube_caustic_scaling}
    P(I) \sim I^{-3} \, , \hspace{20pt} \text{ for } I \gg 1.
\end{equation}
A representation of this effect is shown in Fig. \ref{fig:intensity_histogram_caustics}. Here, for the sake of simplicity, we assume that the intensity histogram for an unlensed pulsar may be described by a Gaussian distribution centered at $I = 1$, as shown in blue. We then recompute the histogram of this same distribution following scattering by a single, perturbed lens, with parameters identical to those used to produce the illustrative example of Fig. \ref{fig:lens_map_intensity_profile}. This lensed distribution is shown in red, where we observe a distinctively more pronounced tail at higher intensities, following an inverse-cube law. Notably, this scaling differs from the prediction for the magnification distribution in standard diffractive interstellar scintillation (DISS) \cite{CordesChernoff1997}.

At present, there may be some observational hints for interstellar caustics. For instance, single-pulse studies of a multitude of millisecond pulsars have revealed that the energy distributions possess an approximately log-normal shape \cite{oslowski_timing_2014, shannon_limitations_2014}. More recently, machine learning analysis of the Vela pulsar B0833-45 yielded the identification of so-called ``mini-giant pulses'', whereby the intensity exceeds that of the average pulse by a factor of ten \cite{lousto_vela_2022}. These findings are qualitatively consistent with the appearance of caustics on short timescales, in line with the proposal we have described in the preceding sections. Further analyses may include a comparison of the pulse luminosity functions for weakly vs strongly scintillating pulsars, pulsars with observable inverted arclets, or pulsars that are known to have multiple scintillating screens. 

\section{Wave Optics} \label{sec:wave-optics}

In the previous sections, we have sought to explain the absence of caustics in pulsar scintillation using only refractive scattering effects. In fact, it was this restriction to refractive processes that enabled us to work entirely within the regime of geometric optics. However, an alternative perspective is that caustics are eliminated by diffractive effects produced by substructure within discrete, intermittent lenses. Evaluating this possibility requires a full wave optics calculation of the Kirchhoff-Fresnel integral. In particular, we are interested in computing the resulting intensity profile in the vicinity of the caustics, in order to determine whether substructure is capable of eliminating them by means of diffractive effects. The required procedure is rather involved. Thus, in this section, we limit ourselves to only a summary of our methodology, while relegating additional details to Appendices \ref{app:picard-lefschetz-theory} and \ref{app:jacob-anger-expansion}. For the sake of brevity, we also restrict the theoretical treatment to scattering by a single lens; the double-lens case is nearly identical.

\subsection{Solving the Kirchhoff-Fresnel Integral} \label{subsec:solving-kirchhoff-fresnel}

We noted above that treating diffractive scattering by a single lens requires a full wave optics calculation of the Kirchhoff-Fresnel integral, which, we recall, is given in dimensionless form by Eq. \eqref{eqn:kirchhoff_fresnel_single} as
\begin{equation} \label{eqn:kirchhoff_fresnel_single_repeat}
    F_1(y) = \sqrt{\frac{\nu}{2 \pi i}} \int_{-\infty}^\infty e^{ i \nu T_1(x, y)} \, dx \, ,
\end{equation}
such that the associated intensity profile is in turn given by $I_1(y) = |F_1(y)|^2$. Clearly, this integral is oscillatory and thus does not generally converge when computed over the real line. In particular, we are unable to straightforwardly apply standard numerical methods to obtain a result for the wave field.

To circumvent this issue, we employ an approach called Picard-Lefschetz theory. It was first introduced to physics in the context of Chern-Simons theory \cite{witten_analytic_2011} but has been much more recently applied to treat various problems involving plasma lensing of radio sources \cite{feldbrugge_oscillatory_2023, feldbrugge_multiplane_2023}. Naturally, we will follow the approach of the latter. The method proceeds by deforming the desired integration domain into a contour in the complex plane. In practice, this is achieved by flowing the integration domain along the negative gradient of the real part of the analytic continuation of the exponent $i \nu T_1(z, y)$, where $z$ is a parameter on the complex plane. Ultimately, the contour obtained by this procedure is the union of finitely many Lefschetz thimbles. Naturally, on each of these thimbles, the imaginary part of the exponent takes a constant value. Thus, along this contour, Eq. \eqref{eqn:kirchhoff_fresnel_single_repeat} is no longer oscillatory, and we are able to implement standard numerical techniques to compute the result.  For completeness, additional details concerning this procedure are provided in Appendix \ref{app:picard-lefschetz-theory}, and a thorough review of these methods may also be consulted in Ref. \cite{feldbrugge_oscillatory_2023}.

\begin{figure*}[t]
    \includegraphics[width=\linewidth]{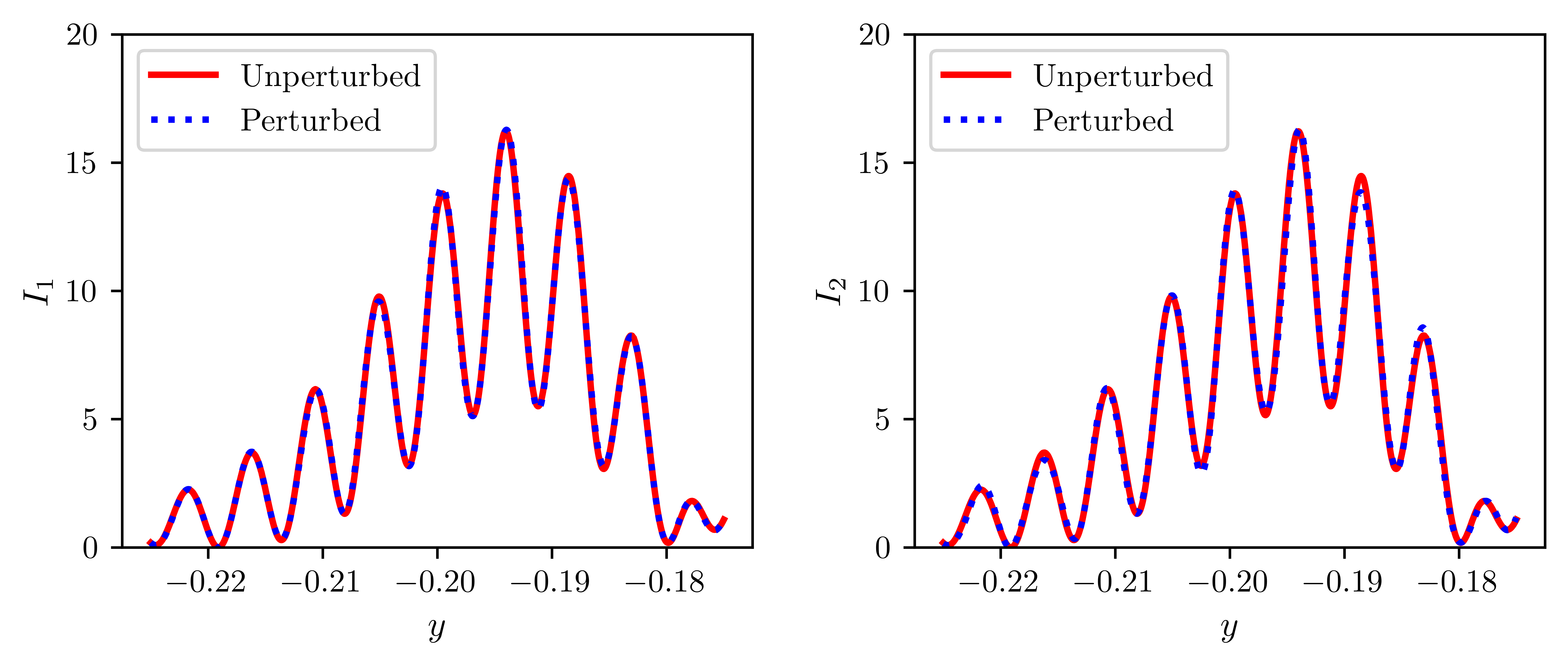}
    \caption{\label{fig:intensity_wave_optics_near_caustic} Intensity profile for scattering in the wave optics regime, near a caustic. Results are computed for an unperturbed (solid red) and perturbed (dotted blue) Lorentzian lens, in both the single-lens (left) and double-lens (right) cases. The Bessel function expansion of the wave field is truncated $|m| \leq 10$, and the plots are generated for parameters $\nu = 1000$, $\kappa_0 = 1$, $\kappa_1 = 25$, $\lambda = 10^{-3}$, and $D = 2$.}
\end{figure*}

However, performing this calculation directly for our purposes is computationally expensive, particularly in cases where we treat the time delay with a fine-grained substructure scale. Thus, we may apply some analytic tricks to render the problem both more tractable and more illuminating. To begin, we recall that the time delay for the single-lens case is given by
\begin{equation} \label{eqn:full_time_delay_single}
    T_1(x, y) = \frac{1}{2} (x - y)^2 + \frac{\kappa_0}{1 + x^2} + 2 \kappa_1 \lambda^2 \sin(x / \lambda) \, .
\end{equation}
The presence of the sinusoidal term enables us to apply the Jacobi-Anger expansion, which has been used in the radio scattering literature to explicitly compute the Kirchhoff-Fresnel integral for a sinusoidal phase screen \cite{beach_diffraction_1997}. Namely, we have
\begin{equation} \label{eqn:jacobi_anger_expansion}
    e^{i (2 \nu \kappa_1 \lambda^2) \sin(z / \lambda)} = \sum_{m=-\infty}^\infty J_m(2 \nu \kappa_1 \lambda^2) e^{i m x / \lambda} \, ,
\end{equation}
where the $J_m$ denote the Bessel functions of the first kind, of order $m$. Crucially, we observe that the argument of each Bessel function is precisely the regime parameter $\epsilon_1 = 2 \nu \kappa_1 \lambda^2$. For our purposes, it is then easy to show that this result may be substituted into Eq. \eqref{eqn:kirchhoff_fresnel_single_repeat} to yield the following expression for the wave field:
\begin{equation} \label{eqn:kirchhoff_fresnel_expansion_single}
    F_1(y) = \sqrt{\frac{\nu}{2 \pi i}} \sum_{m=-\infty}^\infty F_{1,m}(y) \, .
\end{equation}
Here,
\begin{eqnarray} \label{eqn:kirchhoff_fresnel_term_single}
    F_{1,m}(y) &= &J_m(\epsilon_1) \exp \left( i \frac{m}{\lambda} \left[ y - \frac{m}{2 \lambda \nu} \right] \right) \nonumber \\
    & & \int_{-\infty}^\infty \exp \left(i \nu T_0\left(x, y - \frac{m}{\lambda \nu}\right) \right) \, dx \, ,
\end{eqnarray}
where $T_0$ denotes the time delay corresponding to an unperturbed Lorentzian lens (i.e., where the substructure convergence $\kappa_1$ vanishes). As a result, we have expressed the Kirchhoff-Fresnel integral for a single, perturbed Lorentzian lens as the sum of infinitely many Kirchhoff-Fresnel integrals, each of which corresponds to an unperturbed lens. The most important fact that can be gleaned from this result has to do with the fact that the Bessel functions of the first kind obey the inequality (see Eq. 9.1.62 in \S 9.1 of Ref. \cite{abramowitz_handbook}):
\begin{equation} \label{eqn:bessel_function_inequality}
    |J_m(\theta)| \leq \frac{1}{|m|!} \left( \frac{\theta}{2} \right)^{|m|} \, .
\end{equation}
In our case, $\theta = \epsilon_1$. Since the regime of wave optics is defined by the condition $\epsilon_1 \ll 1$, we clearly have $|J_m(\theta)| \ll 1$ for any $m \neq 0$. Thus, we expect the infinite expansion in Eqs. \eqref{eqn:kirchhoff_fresnel_expansion_single}-\eqref{eqn:kirchhoff_fresnel_term_single} to be dominated by the zeroth term, such that
\begin{equation} \label{eqn:zeroth_term_approximation_single}
    F_1(y) \approx \sqrt{\frac{\nu}{2 \pi i}} \int_{-\infty}^\infty e^{ i \nu T_0(x, y)} \, dx \, ,
\end{equation}
where we have used the fact that $J_0(\epsilon_1) \approx 1$. The double-lens case is entirely analogous, though we relegate the details to Appendix \ref{app:jacob-anger-expansion}. Effectively, this result suggests that, in the wave optics regime, the addition of substructure in the lens has a negligible effect on the wave field at the observer. Consequently, we do not expect that any diffractive effects associated with this substructure are capable of eliminating caustics in the intensity profile.

\subsection{Intensity Profile Near Caustics} \label{subsec:intensity-profile-near-caustics}

To verify the above insight, we must numerically compute the intensity profile using Eqs. \eqref{eqn:kirchhoff_fresnel_expansion_single}-\eqref{eqn:kirchhoff_fresnel_term_single} for the single-lens case. For completeness, we also perform the same calculation in the double-lens case, using the nearly identical expansion provided in Appendix \ref{app:jacob-anger-expansion}. In particular, as noted previously, we apply Picard-Lefschetz theory by deforming the real line into a union of Lefschetz thimbles in the complex plane. From here, standard numerical techniques are applied to compute the desired integral. Crucially, this procedure must be carried out for each term in the expansion, such that deformation of the integration domain for the $m$th term is performed using the analytic continuation of $i \nu T_0(x, y - m / \lambda \nu)$. In practice, then, the infinite sum is truncated after a finite number of terms, which is justified in light of the Bessel function inequality in Eq. \eqref{eqn:bessel_function_inequality}. Finally, we are especially interested in the intensity profile near the caustics of the unperturbed Lorentzian lens, which according to Eqs. \eqref{eqn:unperturbed_caustic_positions}-\eqref{eqn:beta} are located at
\begin{equation} \label{eqn:unperturbed_caustic_positions_repeat}
    y_\pm = x_\pm - \frac{2 x_\pm}{(1 + x_\pm)^2} \, ,
\end{equation}
where $x_\pm = \pm \sqrt{\sqrt[3]{4 + 2 \sqrt{6}} + \sqrt[3]{4 - 2 \sqrt{6}} - 1}$ given our fiducial value for the convergence $\kappa_0 = 1$. As such, we pay special attention to resolving the intensity profile in the vicinity of these points.

The result of this calculation, performed for both the single- and double-lens cases, is provided in Fig. \ref{fig:intensity_wave_optics_near_caustic}, where, we plot the near-caustic intensity profile before (solid red) and after (dotted blue) the addition of substructure. Most importantly, we observe that our previous suspicion is vindicated: in the regime of wave optics, the addition of substructure only negligibly alters the intensity profile of the pulsar. Additionally, we find that the largest difference from the unlensed profile is induced by the $m = \pm 1$ terms in the infinite series, with subsequent additions negligible. This is indeed the expected result, given that, according to Eq. \eqref{eqn:bessel_function_inequality}, the upper bound on the magnitude of successive terms exhibits an exponential decay in $|m|$. This fact holds true even in the vicinity of $y_\pm$, and we are thereby forced to conclude that substructure is incapable of eliminating caustics in the wave optics regime where $\epsilon \ll 1$. Finally, although Fig. \ref{fig:intensity_wave_optics_near_caustic} is generated for only a single choice of parameters, we note that these conclusions hold irrespective of the choice of observing frequency $\nu$ and lens parameters $\kappa_1$, $\lambda$, and $D$, so long as we take care to remain firmly within the wave optics regime. As such, our results indicate that caustic destruction following the addition of substructure only becomes manifest when scattering is dominated by refractive effects.

\section{Conclusion}

Coherent radio emission from pulsars serves as a powerful probe of ISM structure. By studying observed interference effects that result from propagation through the ionized medium, we can infer key characteristics of the intervening plasma. These inferences critically depend on correctly identifying the dominant scattering regime. In recent years, studies have shown that, for several sight-lines, pulsar scintillation can be accounted for by refractive scattering through discrete, intermittent lenses \citep{brisken_100_2010, sprenger_double-lens_2022, zhu_pulsar_2023, chen_transient_2025}. However, a salient challenge to the universality of this picture lies in the fact that ordinary scintillation does not typically exhibit radio caustics (a generic prediction of refractive optics). In this study, we proposed that this challenge may be overcome by introducing small-scale substructure within otherwise smooth scattering structures distributed intermittently along the line of sight. In particular, the effect of this perturbation is to replace the caustics of the background lens with a much larger number of narrow caustics (which we call ``microcaustics’’) in the unfiltered intensity profile of the source. By time-averaging this profile over a finite resolution limit (as is typically done to eliminate intrinsic pulse-to-pulse variability in the raw dynamic spectra of pulsars), these intensity peaks are effectively ``washed out’’. This effect may suppress radio caustics without the need to invoke any diffractive volumetric scattering effects.

To evaluate this proposal, we study coherent radio scattering by either one or two one-dimensional thin screens in the limit of geometric optics. Within this framework, we demonstrate the desired caustic suppression effect for an arbitrary choice of the dimensionless substructure convergence $\kappa_1$ and scale $\lambda$. Subsequently, we generalize this result by explicitly treating the intensity profile in the vicinity of caustics by application of the stationary phase approximation, through which we obtain an analytic expression for the width of any given microcaustic as a function of its location on the lens. Ultimately, for a fiducial, observationally informed value of the temporal resolution limit $\Delta t$, this expression allows us to identify the region of the $(\kappa_1, \hat{\lambda})$ substructure parameter space in which the desired caustic suppression obtains. Naturally, these parameters may be related to the excess electron density associated with the addition of substructure. As such, after imposing further restrictions on the parameter space to ensure that we are situated in the regime of perturbative, refractive substructure, we can draw inferences concerning the range of electron densities and substructure scales that enable caustic suppression.

In particular, our analysis suggests that, in the case of scattering by a single, au-scale lens, the desired caustic destruction effect is borne out for an excess electron column density lying approximately within the range $10^{10}\,{\rm cm}^{-2} \lesssim \delta N_{e,1} \lesssim 10^{14}\,{\rm cm}^{-2}$ with a transverse scale of $\lesssim 10^{-2}\,{\rm au}$. If the density perturbations are isotropic/spherical, then the excess electron volume density must exceed $\sim 1\,{\rm cm}^{-3}$ . In the double-lens case, the relevant constraints are largely analogous, despite fluctuating slightly in response to varying the inter-lens spacing.  The fact that the lower limit on the excess electron volume density exceeds the typical values for the warm ionized medium by roughly an order of magnitude \citep{Haffner2009RvMP...81..969H, Fierre2001RvMP...73.1031F}  is consistent with a picture of scintillation arising from scattering off of structures elongated along the line of sight \citep{pen_pulsar_2014}. Ultimately, our results indicate that if all observations of pulsar scintillation may indeed be accounted for by a purely refractive, intermittent picture, as we have hypothesized, then the absence of caustics from these observations allows us to draw physical conclusions concerning the characteristics of discrete structures within the intervening plasma. In other words, the absence of caustics itself serves as an additional probe of structure in the ISM.

\begin{acknowledgments}
We thank Susan Clark, Marten van Kerkwijk, Tim Sprenger, Dan Stinebring, and Ue-Li Pen for helpful discussions and comments. NA acknowledges support from the Vice Provost for Undergraduate Education at Stanford University.
\end{acknowledgments}

\appendix

\section{Analytic Microcaustic Width Contours} \label{app:analytic_countour_line}

In this Appendix, we derive an approximate analytic relation for the contour line $\mathcal{W}^{(t)}_{1, \mathrm{max}} = \Delta t$ in the single-lens case. To begin, recall from Eq. \eqref{eqn:lens_map_derivative_single_detail} that the derivative of the lens map is
\begin{equation}
    \xi_1'(x) = 1 - \frac{ 2 \kappa_0 (1 - 3 x^2)}{(1 + x^2)^3} - 2 \kappa_1 \sin(x / \lambda) \, .
\end{equation}
For our fiducial value $\kappa_0 = 1$, the first two terms on the right-hand side of this expression are (absolutely) bounded above by $1.5$. Additionally, we recall that the location of a caustic point $x_*$ on the lens must satisfy $\xi_1'(x_*) = 0$. Therefore, in the regime $\kappa_1 \gg 1$ that interests us, it is easy to see that $\sin(x_* / \lambda) \simeq 0$. Consequently, we also have $\cos(x_* / \lambda) \simeq \pm 1$. Next, note that
\begin{equation}
    \xi_1''(x) = - \frac{ 24 \kappa_0 (x^3 - x)}{(1 + x^2)^4} - \frac{2 \kappa_1}{\lambda} \cos(x / \lambda) \, .
\end{equation}
In this case, the first term on the right-hand side is (absolutely) bounded above by $\sim 4.67$ for our fiducial value $\kappa_0 = 1$. As such, the right-hand side is dominated by the second term since $\kappa_1 \gg 1$ and $\lambda \ll 1$. Therefore, for any caustic point $x_*$, we have
\begin{equation}
    \left| \xi_1''(x_*) \right| \simeq \frac{2 \kappa_1}{\lambda} \, ,
\end{equation}
where we have used the fact that $|\cos(x_* / \lambda)| \simeq 1$. Now applying the result in Eq. \eqref{eqn:microcaustic_width_single}, we have
\begin{equation}
    \mathcal{W}_1 = \frac{2}{|\xi_1''(x_*)|} = \frac{\lambda}{\kappa_1} \, .
\end{equation}
Since this holds for any caustic point $x_*$, we can write
\begin{equation}
    \lambda = \mathcal{W}_{1,\mathrm{max}} \kappa_1 \, ,
\end{equation}
which is a direct proportionality relation. Rewriting this result in units of time using Eq. \eqref{eqn:temporal_microcaustic_width}, we obtain
\begin{equation}
     \hat{\lambda} = (v_p \Delta t) \kappa_1 \, ,
\end{equation}
for the $\mathcal{W}_{1,\mathrm{max}}^{(t)} = \Delta t$ contour line, as desired.

\section{Picard-Lefschetz Theory} 
\label{app:picard-lefschetz-theory}

The application of Picard-Lefschetz theory in astrophysical radio scattering has been explored in a number of recent studies (see e.g., Refs. \cite{Jowregime2023}, \cite{feldbrugge_multiplane_2023}, and \cite{feldbrugge_oscillatory_2023}). As such, in this Appendix, we shall not attempt to repeat a complete description of this method. Rather, we will simply provide a brief summary of the relevant equations and procedures for the context of scattering by an unperturbed one-dimensional Lorentzian lens. As described in Sec. \ref{sec:wave-optics} above (and elaborated upon in Appendix \ref{app:jacob-anger-expansion} below), the cases of scattering by a perturbed Lorentzian lens and of scattering by two lenses may both be reduced to this simpler case.

\begin{figure}[t]
    \centering
    \includegraphics[width=\linewidth]{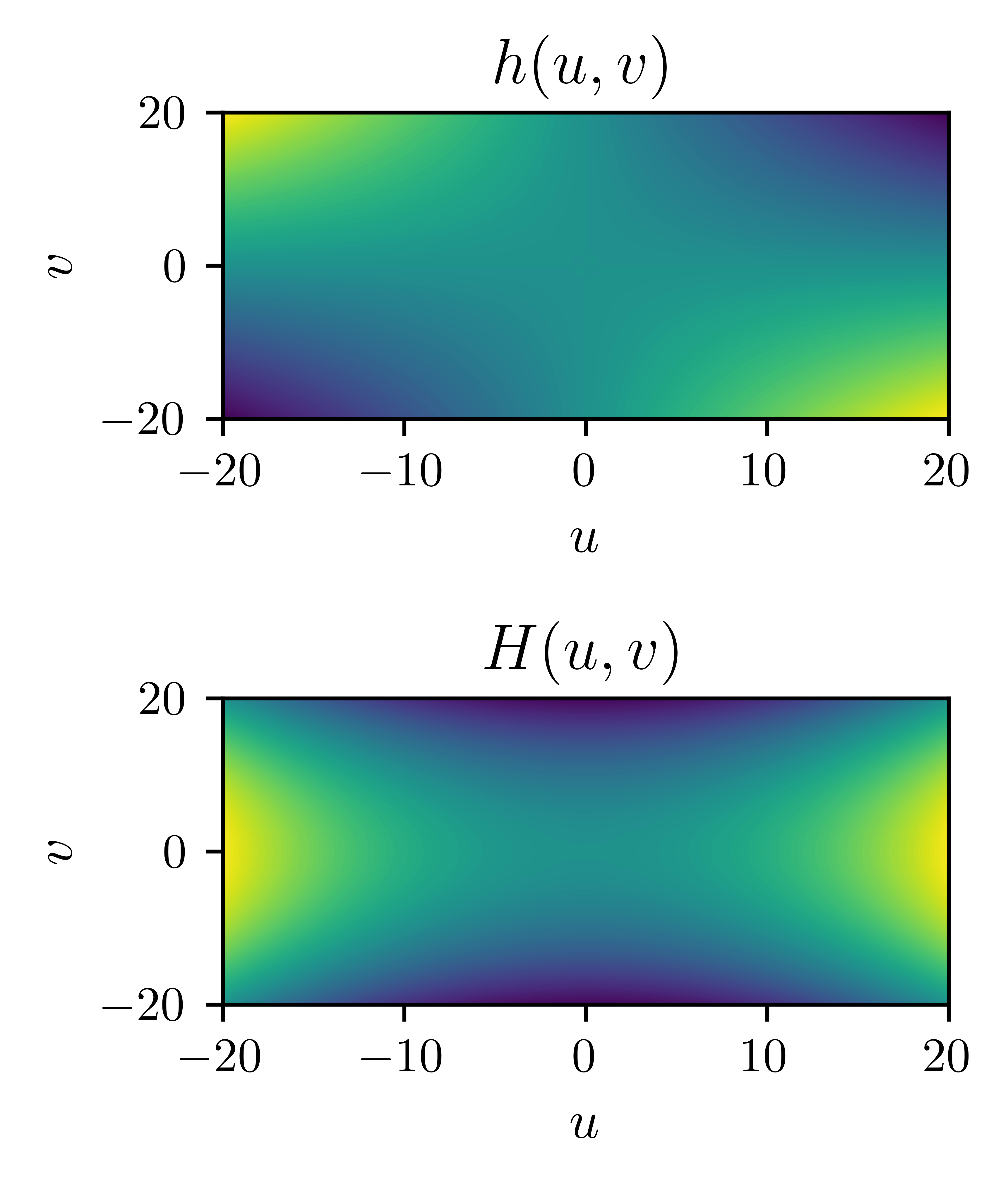}
    \caption{Contour plots of the real part $h$ (upper) and imaginary part $H$ (lower) of the complex Kirchhoff-Fresnel integrand exponent $i \nu T(u + iv, y)$, on the $uv$-plane.}
    \label{fig:h_functions} 
\end{figure}

Our objective is to solve the Kirchhoff-Fresnel integral exactly in the regime of wave optics. For a single, one-dimensional, unperturbed Lorentzian lens, this takes the form
\begin{equation} \label{eqn:kirchhoff_fresnel_unperturbed}
    F_0(y) = \sqrt{\frac{\nu}{2 \pi i}} \int_{-\infty}^\infty e^{i \nu T_0(x, y)} \, dx \, ,
\end{equation}
where the time delay $T_0(x, y)$ is given by
\begin{equation} \label{eqn:time_delay_unperturbed}
    T_0(x, y) = \frac{1}{2} (x - y)^2 + \frac{\kappa_0}{1 + x^2} \, .
\end{equation}
Clearly, this integral is oscillatory, and thus cannot be treated immediately using standard numerical techniques. To circumvent this issue, we promote the exponent in the integrand to a complex function $i \nu T(u + iv, y)$, having performed the substitution $x \mapsto u + i v$. From here, we decompose this function into its real and imaginary parts
\begin{equation} \label{eqn:time_delay_real_imaginary_decomp}
    i \nu T(u + iv, y) = h(u, v) + i H(u, v) \, ,
\end{equation}
where
\begin{align} \label{eqn:h_functions}
    h(u, v) &= \nu v (y - u) + \frac{2 \nu \kappa_0 u v}{(1 + u^2 - v^2)^2 + 4 u^2 v^2} \, , \\
    H(u, v) &= \frac{\nu}{2} (u^2 - v^2 - 2 u y + y^2) \nonumber \\
    &\hspace{10pt}+ \frac{\nu \kappa_0 (1 + u^2 - v^2)}{(1 + u^2 - v^2)^2 + 4 u^2 v^2} \, .
\end{align}
For illustrative purposes, a plot of each of these functions on the $uv$-plane is provided in Fig. \ref{fig:h_functions}. The $h$-function is particularly relevant for our analysis henceforth. In particular, we may compute its complex gradient which is defined as
\begin{equation} \label{eqn:complex_gradient_h}
    \nabla h = \nabla_{u + iv} h \equiv \nabla_u h + i \nabla_v h \, .
\end{equation}
In particular, we have
\begin{eqnarray} \label{eqn:nabla_h_u}
    \nabla_u h &= &- \nu v + \frac{2 \nu \kappa_0 v}{(1 + u^2 - v^2)^2 + 4 u^2 v^2} \nonumber \\
    & &- \frac{8 \nu \kappa_0 u^2 v (1 + u^2 + v^2)}{[(1 + u^2 - v^2)^2 + 4 u^2 v^2]^2} \, ,
\end{eqnarray}
and 
\begin{eqnarray} \label{eqn:nabla_h_v}
    \nabla_v h &= & \nu (y - u) + \frac{2 \nu \kappa_0 u}{(1 + u^2 - v^2)^2 + 4 u^2 v^2} \nonumber \\
    & &+ \frac{8 \nu \kappa_0 u v^2 (1 - u^2 - v^2)}{[(1 + u^2 - v^2)^2 + 4 u^2 v^2]^2}  \, .
\end{eqnarray}
With these equations in hand, the Lefschetz thimbles may be computed straightforwardly by flowing the integration domain (in our case, $\mathbb{R}$) along the downward flow of $h$. In practice, this is achieved numerically by mapping any individual point $p$ on the real line in the following manner:
\begin{equation} \label{eqn:flowing_integration_domain}
    p \mapsto p - \frac{\nabla h(p)}{|\nabla h (p)|} \eta \, ,
\end{equation}
where $\eta$ is the step size. As discussed in Sec. \ref{sec:wave-optics}, repeating this many times for a large number of points on the integration domain will converge to a set of Lefschetz thimbles lying in the complex plane. Effectively, the real line has been deformed into a contour without crossing any poles. Consequently, computing the desired Kirchhoff-Fresnel integral on this contour will yield the correct result by Cauchy's theorem.

Importantly, the imaginary part of the exponent, the function $H$, will be constant along each of the thimbles in the contour, and thus the integrand along the whole path is no longer oscillatory and can therefore be computed numerically using standard methods (e.g., the trapezoidal method).

\section{Double-lens Jacobi-Anger expansion} \label{app:jacob-anger-expansion}

\begin{figure}[t]
    \centering
    \includegraphics[width=\linewidth]{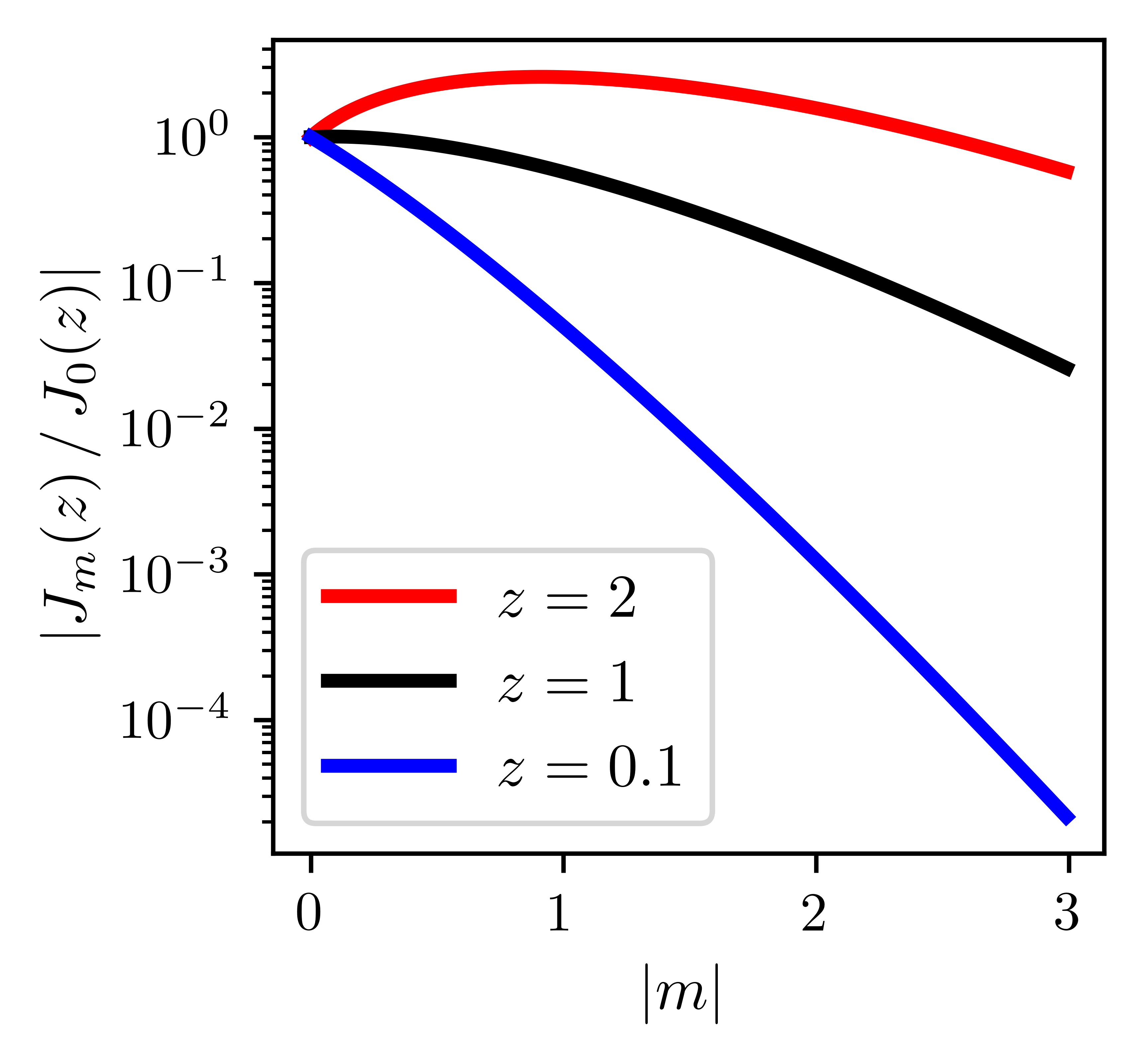}
    \caption{Relative magnitude of Bessel functions of the first kind $J_m(z)$ with order lying in the range $0 \leq |m| \leq 3$, for different values of the argument $z$. For $z \ll 1$, we observe an immediate, rapid decay before reaching $|m| = 1$.}
    \label{fig:bessel_function_falloff} 
\end{figure}

In the double-lens case, the Jacobi-Anger expansion can be applied in nearly exactly the same way as the single-lens case. Here, we recall that the Kirchhoff-Fresnel integral takes the form 
\begin{equation} \label{eqn:kirchhoff_fresnel_double_repeat}
    F_2(y) = \frac{\nu \sqrt{D}}{2 \pi i} \int_{-\infty}^\infty \int_{-\infty}^\infty  e^{i \nu T_2(x_1, x_2, y)} \, dx_1 \, dx_2 \, ,
\end{equation}
where the time delay is given by
\begin{eqnarray} \label{eqn:time_delay_double_detail}
    T_2(x_1, x_2, y) &= &\frac{1}{2} (x_2 - y)^2 + \frac{\kappa_0}{1 + x_2^2} + D \left[\frac{1}{2} (x_1 - x_2)^2 \right. \nonumber \\
    & &\left. + \, 2 \kappa_1 \lambda^2 \sin (x_1 / \lambda) \bigg. \right] \, .
\end{eqnarray}
From this, it is clear that the Kirchhoff-Fresnel integral may be rewritten as 
\begin{equation} \label{eqn:kirchhoff_fresnel_double_modified}
    F_2(y) = \frac{\nu \sqrt{D}}{2 \pi i} \int_{-\infty}^\infty \mathcal{I}_1(x_2)  e^{i \nu T_0(x_2, y)} \, dx_2 \, ,
\end{equation}
where $T_0(x_2, y)$ is the time delay of an unperturbed Lorentzian lens parametrized by $x_2$, and we have defined
\begin{equation} \label{eqn:kirchhoff_fresnel_double_inner}
    \mathcal{I}_1(x_2) = \int_{-\infty}^\infty e^{i \nu D \left[ \frac{1}{2} (x_1 - x_2)^2 + 2 \kappa_1 \lambda^2 \sin (x_1 / \lambda) \right]} \, dx_1 \, .
\end{equation}
We can apply the Jacobi-Anger expansion from Eq. \eqref{eqn:jacobi_anger_expansion} directly to the sinusoidal part. The rest of the integral is simple to solve, and we are left with
\begin{equation}
    \mathcal{I}_1(x_2) = \sqrt{\frac{2 \pi i}{\nu D}} \sum_{m = - \infty}^\infty J_m(2 \nu D \kappa_1 \lambda^2) e^{i \frac{m}{\lambda} (x_2 - \frac{m}{2 \lambda \nu D})} \, ,
\end{equation}
where the $J_m$ are the Bessel functions of the first kind, of order $m$. Importantly, the argument of these Bessel functions is nothing other than the parameter $\epsilon_2 = 2 \nu D \kappa_1 \lambda^2$. Substituting this result back into Eq. \eqref{eqn:kirchhoff_fresnel_double_modified}, we obtain
\begin{equation} \label{eqn:kirchhoff_fresnel_expansion_double}
    F_2(y) = \sqrt{\frac{\nu}{2 \pi i}} \sum_{m=-\infty}^\infty F_{2,m}(y) \, ,
\end{equation}
where
\begin{eqnarray} \label{eqn:kirchhoff_fresnel_term_double}
    F_{2,m}(y) &= &J_m(\epsilon_2) \exp \left( i \frac{m}{\lambda} \left[ y - \frac{m}{2 \lambda \nu} \left( 1 + \frac{1}{D} \right) \right] \right) \nonumber \\
    & & \int_{-\infty}^\infty \exp \left(i \nu T_0\left(x_2, y - \frac{m}{\lambda \nu}\right) \right) \, dx_2 \, .
\end{eqnarray}
Apart from a difference in the phase (due to the inclusion of the parameter $D$), we observe that this result is identical to the single-lens equivalent in Eqs. \eqref{eqn:kirchhoff_fresnel_expansion_single}-\eqref{eqn:kirchhoff_fresnel_term_single}. Therefore, in the same manner, we remark that the Bessel functions $J_m$ obey the inequality in Eq. \eqref{eqn:bessel_function_inequality}. Thus, in the diffractive regime where $\epsilon_2 \ll 1$, the magnitude of successive terms falls off rapidly, as shown in Fig. \ref{fig:bessel_function_falloff}. Consequently, the expansion is dominated by the zeroth term, such that 
\begin{equation} \label{eqn:zeroth_term_approximation_double}
    F_2(y) \approx \sqrt{\frac{\nu}{2 \pi i}} \int_{-\infty}^\infty e^{ i \nu T_0(x_2, y)} \, dx_2 \, ,
\end{equation}
which is identical to the single-lens result in Eq. \eqref{eqn:zeroth_term_approximation_single}. We confirm this fact numerically in the right panel of Fig. \ref{fig:intensity_wave_optics_near_caustic}, where, after computing the Bessel function expansion up to $|m| = 10$, we find that the addition of a sinusoidal phase screen in the diffractive regime yields a negligible difference in the intensity profile near the caustics.

\bibliography{where_caustics}
\end{document}